\documentclass[5p,fleqn,sort&compress]{elsarticle}
\usepackage[T1]{fontenc}
\usepackage[utf8]{inputenc}
\usepackage{lmodern}
\usepackage{textcomp}
\usepackage{textgreek}
\usepackage{amsmath}
\usepackage{graphicx}
\usepackage{booktabs}
\usepackage{multirow}
\usepackage{array}
\usepackage{enumitem}
\usepackage[font=small,labelfont=bf,labelsep=period]{caption}
\usepackage[final]{microtype}
\usepackage{url}

\mathchardef\UrlBigBreakPenalty=10000
\usepackage[detect-all]{siunitx}
\usepackage[colorlinks=true,linkcolor=blue!50!black,citecolor=blue!50!black,urlcolor=blue!50!black]{hyperref}
\hypersetup{pdftitle={A nickel- and molybdenum-lean austenitic stainless steel with enhanced strength and hydrogen resistance},
 pdfauthor={Shengzhao Yang, Lu Song, Sudharsanan Sundaram, Maria Santos Silva, Junhe Lian},
 pdfsubject={Preprint submitted to the International Journal of Hydrogen Energy},
 pdfkeywords={Hydrogen embrittlement, Austenitic stainless steel, Austenite stability, Lean alloying, Hydrogen-assisted cracking}}
\usepackage{float}
\usepackage{stfloats}

\journal{International Journal of Hydrogen Energy}

\begin{document}

\begin{frontmatter}

\title{A nickel- and molybdenum-lean austenitic stainless steel with enhanced strength and hydrogen resistance}

\author[a]{Shengzhao Yang}
\author[b]{Lu Song}
\author[a]{Sudharsanan Sundaram}
\author[a,b]{Maria Santos Silva}
\author[a,c]{Junhe Lian\corref{cor1}}
\ead{junhe.lian@ibf.rwth-aachen.de}
\cortext[cor1]{Corresponding author.}

\address[a]{Department of Mechanical Engineering, Aalto University, 02150 Espoo, Finland}
\address[b]{VTT Technical Research Centre of Finland Ltd, P.O. Box 1000, FI-02044 VTT, Finland}
\address[c]{Chair of Forming Technologies, Institute of Metal Forming, RWTH Aachen University, Intzestrasse 10, 52072 Aachen, Germany}

\begin{abstract}
Lean austenitic stainless steels replace costly nickel and molybdenum partly by nitrogen and chromium. These elements stabilize the austenite against \textalpha{}$^{\prime}$-martensite, but chromium is predicted to raise hydrogen uptake. This study, therefore, aims to determine which effect controls the hydrogen resistance. The lean grade 316plus (EN 1.4420) is compared with 316L after the same cathodic pre-charging of a surface layer. Tensile tests, thermal desorption spectroscopy, electron backscatter diffraction, ferrite measurements, and edge-crack statistics follow the hydrogen from uptake to cracking. The lean grade is stronger and absorbs about twice as much hydrogen, yet charging reduces its total elongation by only 2.2\%, against 9.7\% for 316L. Its austenite remains stable, whereas in 316L, \textalpha{}$^{\prime}$-martensite forms within deformation twins and the edge cracks run through martensite-rich regions. Austenite stability, rather than a low hydrogen uptake, mainly controls the hydrogen resistance and offers a design criterion for stronger and cheaper lean grades.
\end{abstract}

\begin{keyword}
Hydrogen embrittlement \sep Austenitic stainless steel \sep Austenite stability \sep Lean alloying \sep Hydrogen-assisted cracking
\end{keyword}

\end{frontmatter}

\section{Introduction}

Hydrogen embrittlement (HE) is a material degradation process that impedes the application of hydrogen fuel with low pollution. The main product of hydrogen fuel after combustion is H\textsubscript{2}O (water) rather than polluting NO\textsubscript{x} and CO\textsubscript{x}, which is more environmentally friendly compared with traditional fossil fuels \cite{r1}. Furthermore, hydrogen fuel is favored because of its high energy density. For compressed gaseous hydrogen (700~bar at room temperature), its specific energy density is 120~MJ/kg, which is much higher than that of kerosene (43~MJ/kg) \cite{r2}. Nevertheless, HE might be a risk to hydrogen storage and transportation equipment, such as leakage and explosions in hydrogen pipelines. So far, several hypotheses have been proposed to explain this HE-induced degradation. Two hypotheses are most accepted: (I) hydrogen-enhanced localized plasticity (HELP). This theory believes that hydrogen would accelerate the mobility of dislocations, thus leading to premature failure \cite{r3,r4}. (II) hydrogen-enhanced decohesion (HEDE). This theory argues that hydrogen would decrease the atomic bonding of the matrix, accelerating the fracture process \cite{r5}. Those two hypotheses would sometimes be combined to explain the HE phenomena \cite{r5,r6}. Other theories also explain the detrimental effect of HE, but are less focused, including hydrogen-enhanced strain-induced vacancies \cite{r7}, metallic hydride formations \cite{r8,r9}, and hydrogen molecule recombination \cite{r10}. Despite their differences, those theories commonly believe that hydrogen would enter the matrix from the hydrogen environment, aggravate the microstructure, and thus degrade the mechanical properties \cite{r11}. Coupled models of hydrogen diffusion and damage describe this degradation \cite{r12}.

Various metallic materials, such as bainitic steels \cite{r13}, nickel-based alloys \cite{r14}, pipeline steels \cite{r15}, and austenitic stainless steels, have been widely applied in the hydrogen environment. Among them, 316L austenitic stainless steel attracts the attention of researchers, since it has numerous advantages, especially its great corrosion resistance. The 316L also performs well in resisting HE, which can be attributed to its austenitic matrix with low hydrogen sensitivity and hydrogen diffusivity (10\textsuperscript{\textminus{}15}--10\textsuperscript{\textminus{}14}~m\textsuperscript{2}/s) \cite{r11}. Currently, it is widely used in pipelines for transporting liquid with hydrogen sources, such as liquid hydrogen and seawater. Despite this, the impact of HE still cannot be ignored \cite{r16}. For instance, Herms et~al.~\cite{r17} compared the tensile properties of the 316L sample with and without hydrogen charging; they observed brittle cracking after hydrogen charging, which resulted in severe elongation loss (decrease from 55\% to 15\%). Given that, researchers have tried to relieve HE in 316L. Agyenim-Boateng et~al.~\cite{r18} utilized the laser peening (LP) method to improve the HE resistance of the 316L sheet and decrease the elongation loss value from 13.9\% to 9.4\%; they attributed this improvement to the imposed residual compressive stresses after the LP process, which lowered hydrogen diffusivity. Claeys et~al.~\cite{r19} decreased the elongation loss value (from 3.2\% to 1.2\%) of additively manufactured 316L via heat treatment; they believe removing residual stresses is the main reason for that decrease. Other methods have also been employed to create protective layers to resist HE, such as coating \cite{r20} and laser shock peening \cite{r21}. However, these methods are challenging for components that have complex structures, increase production costs, and the protective layers may peel off or wear out over time. Another feasible approach is sacrificial cathodic protection, commonly used in industry \cite{r15}. Despite its effectiveness, this method requires regular maintenance, and improper cathodic potential can accelerate hydrogen-induced cracking, which is difficult to detect before in-service failure \cite{r22}. Therefore, manufacturing components with inherently suitable materials presents a more reliable solution for industrial applications.

Adding Ni is a feasible and widespread method to improve the HE resistance of austenitic stainless steels, without significantly impairing their strength \cite{r17}. This enhancement can be attributed to the role of Ni in impeding phase transformations during plastic deformation in the hydrogen environment \cite{r23,r24}. In this process, the metastable \textgamma{}-austenite with a face-centered cubic (FCC) structure would transform to \textalpha{}$^{\prime}$-martensite with a body-centered tetragonal (BCT) structure \cite{r25}. The HE resistance of 316L will decrease simultaneously due to the higher hydrogen diffusivity (about 2~$\times$~10\textsuperscript{\textminus{}14}~m\textsuperscript{2}/s) \cite{r26} and the sensitivity of \textalpha{}$^{\prime}$-martensite. Nevertheless, it is expensive to add a large amount of Ni to the alloys, given the high cost of Ni. It is a trade-off between high HE resistance and low production cost for producers. Lean grades therefore replace part of the costly nickel and molybdenum by manganese, nitrogen and chromium. Mao et~al. demonstrated that manganese contributes to enhanced HE resistance in Ni-reduced austenitic stainless steels by stabilizing the austenite phase; however, it also promotes an increased hydrogen diffusion rate \cite{r27}. In another study by Mao et~al.~\cite{r28}, they reduced the Ni content in 316L (from 13.10~wt.\% to 6.02~wt.\%) while simultaneously increasing the nitrogen (from 0.04~wt.\% to 0.31~wt.\%) and manganese (from 2.04~wt.\% to 11.60~wt.\%) levels. This compositional modification was shown to alleviate stress concentrations at grain boundaries in hydrogen-charged (HC) specimens and improve the HE resistance. The HE resistance of 316-type steels rises with their nickel equivalent, and no embrittlement occurred in hydrogen gas above a nickel equivalent of 27\% \cite{r29}. For low-nickel grades, the resistance follows the stability of the austenite against \textalpha{}$^{\prime}$-martensite \cite{r30}.

However, the elements that stabilize a lean austenite can also raise its hydrogen uptake. Chromium and manganese, two of these elements, are predicted to increase the hydrogen solubility of austenite \cite{r31,r32}. A lean grade can therefore be more stable and absorb more hydrogen at the same time, two changes that push its resistance in opposite directions. For 316plus itself, a recent study found a loss of ductility after deep charging although little \textalpha{}$^{\prime}$-martensite formed \cite{r33}, so a high stability alone does not ensure the resistance. That study tested no reference grade under the same charging, and the correlations with austenite stability \cite{r29,r30} rank steels by their stability alone. As a result, the design of lean grades is limited by an incomplete understanding of the competition between the two changes where cracks start.

This study, therefore, aims to determine the dominant effect, austenite stability or hydrogen uptake, on the hydrogen resistance of a nickel- and molyb\-de\-num-lean austenitic stainless steel. The lean grade 316plus (EN~1.4420), in which nitrogen and chromium replace part of the nickel and molybdenum, is compared with conventional 316L (EN~1.4404) from the same producer, in the same thickness and condition and charged by the same procedure. Its higher chromium and manganese contents can raise both its stability and its hydrogen uptake, so the pair can test the two candidate causes against each other. Both steels are examined from the hydrogen uptake through the strain-induced transformation to the edge cracks in the charged surface layer. The comparison thus tests austenite stability as a design criterion for stronger and cheaper austenitic steels in hydrogen infrastructure.

\section{Materials and methods}

\subsection{Materials}

In this study, two steel sheets (316L and 316plus) with 1.5~mm thickness were received after cold rolling and solution annealing from Outokumpu (Helsinki, Finland). Compared to 316L, 316plus contains more chromium and nitrogen and less nickel and molybdenum \cite{r34}. The alloy composition was measured with a Belec Lab 3000S optical emission spectrometer and a TC 500 alloy analyzer (only for N content). Table~1 gives the means of five spectrometer measurements for all elements except N.

\begin{table*}[!tb]
\caption{Alloy composition of 316L and 316plus.}
\label{tab:1}
\centering
\begin{tabular*}{\textwidth}{@{\extracolsep{\fill}}lS[table-format=1.3]S[table-format=1.3]S[table-format=1.3]S[table-format=1.3]S[table-format=1.3]S[table-format=2.2]S[table-format=1.3]S[table-format=1.2]S[table-format=1.3]S[table-format=1.3]S[table-format=2.2]@{}}
\toprule
 & {C} & {N} & {Si} & {Mn} & {Al} & {Cr} & {Mo} & {Ni} & {Cu} & {Nb} & {Fe} \\
\midrule
316L (wt.\%) & 0.012 & 0.039 & 0.612 & 0.907 & 0.007 & 17.18 & 1.994 & 9.43 & 0.343 & 0.050 & 69.08 \\
316plus (wt.\%) & 0.010 & 0.19 & 0.453 & 1.719 & 0.006 & 20.23 & 0.571 & 8.24 & 0.392 & 0.019 & 68.01 \\
\bottomrule
\end{tabular*}
\end{table*}

The austenite stability of both steels is expressed by the $M_{\mathrm{d}30}$ temperature, at which 50~vol.\% \textalpha{}$^{\prime}$-martensite forms at a true strain of 0.3 \cite{r35}. It is calculated from the composition and the grain size \cite{r29,r36}:
\begin{equation}
\begin{split}
M_{\mathrm{d}30} = {} & 551 - 462(w_{\mathrm{C}} + w_{\mathrm{N}}) - 9.2w_{\mathrm{Si}} - 8.1w_{\mathrm{Mn}} \\
& - 13.7w_{\mathrm{Cr}} - 29(w_{\mathrm{Ni}} + w_{\mathrm{Cu}}) - 18.5w_{\mathrm{Mo}} \\
& - 68w_{\mathrm{Nb}} - 1.42(\nu - 8)
\end{split}
\end{equation}
where $M_{\mathrm{d}30}$ is in \textdegree{}C, $w_{\mathrm{X}}$ is the content of element X in wt.\% (Table~1), and $\nu$ is the ASTM grain size number. A lower $M_{\mathrm{d}30}$ indicates a higher stability of the austenite against the strain-induced transformation to \textalpha{}$^{\prime}$-martensite \cite{r30}. With $\nu$ of 10.00 for 316L and 11.45 for 316plus (Section~2.3), the $M_{\mathrm{d}30}$ is \textminus{}47.4~\textdegree{}C for 316L and \textminus{}103.7~\textdegree{}C for 316plus. Of this difference of \textminus{}56.3~\textdegree{}C, nitrogen contributes \textminus{}69.8~\textdegree{}C and chromium \textminus{}41.8~\textdegree{}C, which together outweigh the destabilizing effect of the lower nickel (+34.5~\textdegree{}C) and molybdenum (+26.3~\textdegree{}C) contents. Manganese contributes \textminus{}6.6~\textdegree{}C, and the other elements and grain refinement together +1.0~\textdegree{}C.

\subsection{Mechanical test and hydrogen charging}

Fig.~1a shows the morphology of the tensile test sample, while the tensile direction is parallel to the rolling direction (RD). The tensile tests were conducted at a quasi-static strain rate of 5~$\times$~10\textsuperscript{\textminus{}4}~s\textsuperscript{\textminus{}1}~in a Zwick/Roell Z020 universal testing machine. Specimens were divided into HC and hydrogen-free (HF) groups. Before the tensile test and HC, the surface of the gauge area was ground with 600\# and 800\# SiC sandpaper to remove the oxidation layer. Subsequently, specimens of the HF group were tested directly. The HC group was charged in a three-electrode glass cell with a polytetrafluoroethylene (PTFE) lid and base (Fig.~1b) \cite{r37}. The specimen was the working electrode, with a platinum wire as the counter electrode and a calomel electrode as the reference, and PTFE tape covered the specimen outside the gauge. As for the HC group, the HC solution is 0.5~mol/L H\textsubscript{2}SO\textsubscript{4} with 20~mg/L thiourea as a hydrogen poison in the charging process, and the charging temperature is 50~\textdegree{}C. After electrochemical charging for 72~h, the charged specimen was taken out immediately for the tensile test. The charging potentials of \textminus{}490~mV and \textminus{}503~mV against the calomel reference electrode were determined by a potentiodynamic scan. Three parallel tests were executed for 316L and 316plus in both uncharged and HC conditions. Hydrogen diffuses slowly in austenite. The permeability and solubility data compiled for austenitic stainless steels \cite{r38} give a diffusivity $D$ of 1.2 to 1.3~$\times$~10\textsuperscript{\textminus{}15}~m\textsuperscript{2}/s at 50~\textdegree{}C, so a charging time $t$ of 72~h yields a characteristic diffusion distance, $2{\left( Dt \right)}^{1/2}$, of about 36~\textmu{}m (Fig.~1c). The two charged layers together therefore occupy about 5\% of the specimen thickness, and the tests probe hydrogen-assisted crack initiation in a charged surface layer rather than the embrittlement of the bulk. The hydrogen embrittlement index of Eq.~(2) is read accordingly, and the hydrogen contents from thermal desorption spectroscopy (TDS, Section~2.4) are averages over a mostly hydrogen-free volume.

\subsection{Material characterization}

Original and fractured samples were cut from 316L and 316plus metallic sheets for electron backscatter diffraction (EBSD) and scanning electron microscopy (SEM). EBSD maps were extracted from the area that is about 0.5~mm and 1.5~mm away from the fracture point because of the low indexing rate of the severely deformed region, as shown in Fig.~1d. A similar approach was applied by Bertsch et~al.~\cite{r39}. Then, the sample surface was ground and polished by a Tegramin-20 automatic polishing machine (Struers company, Denmark). Afterward, the sample surface was polished by a vibrating polishing machine to remove residual scratches and stressed layers. The EBSD images were taken by the JEOL JIB-4700F machine, with a step size of 0.3~\textmu{}m for the undeformed sheets and 0.03 to 0.05~\textmu{}m near the fracture. Grain size distributions, \textSigma{}3 boundaries, the kernel average misorientation (KAM) and the body-centered cubic (BCC)/BCT phase fractions were evaluated from these maps. The grain size distributions were fitted by log-normal functions \cite{r40}, and the phase fractions were taken from the phase maps, as in the EBSD phase analysis of multiphase steels \cite{r41}. The ASTM grain size number $\nu$ follows from the number of grains per unit area, the inverse of the mean grain area of the undeformed maps with twin boundaries merged (126~\textmu{}m\textsuperscript{2} for 316L and 46.1~\textmu{}m\textsuperscript{2} for 316plus), by the planimetric relation of ASTM E1382 \cite{r42}, which gives 10.00 for 316L and 11.45 for 316plus. The SEM images were taken by the Zeiss Sigma VP machine. An MP3C ferrite scope (Helmut Fischer company, Germany) was used to measure the phase fraction of \textalpha{}$^{\prime}$-martensite and \textdelta{}-ferrite. Three measurements were performed at each test point, and their mean was multiplied by the correction factor of 1.7 of Talonen et~al.~\cite{r43}.

\begin{figure*}[!tb]
\centering
\includegraphics[width=\textwidth]{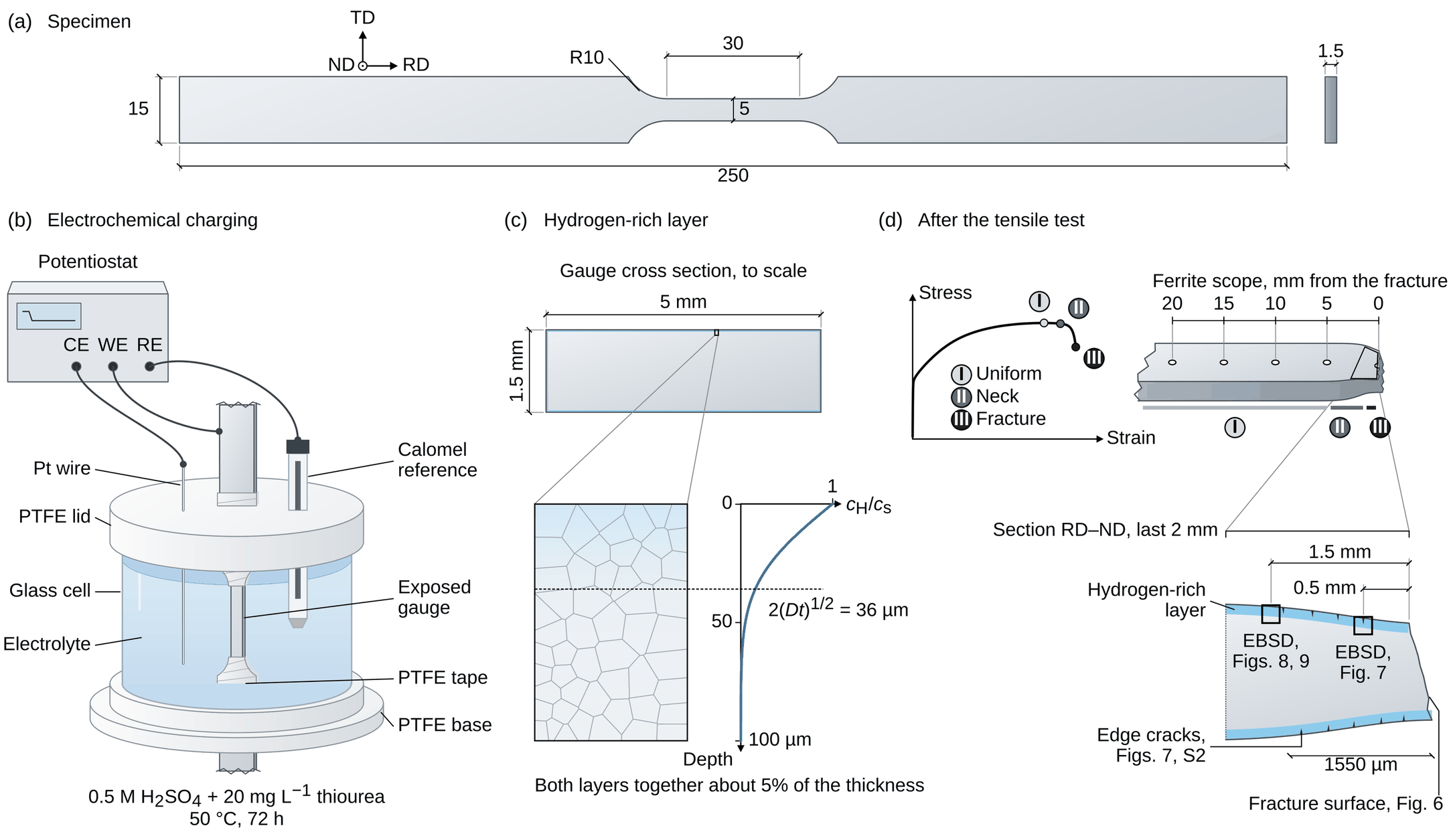}
\caption{Illustration of tensile test specimens, hydrogen charging and analysis positions: (a) Tensile specimen cut along RD, with transverse (TD) and normal (ND) directions indicated, dimensions in mm; (b) Charging cell with the specimen as working (WE), platinum counter (CE) and calomel reference (RE) electrodes; (c) Gauge cross section with the relative hydrogen concentration $c_{\mathrm{H}}/{c}_{\mathrm{s}}$ against the depth $z$; (d) Deformation stages, ferrite scope, EBSD and edge-crack positions on a fractured charged 316L curve.}
\label{fig:1}
\end{figure*}

\subsection{Thermal desorption spectroscopy}

In the TDS test, the dimensions of the test samples were 14~$\times$~4~$\times$~0.85~mm. Test samples were first charged for 72~h. The charging solution, temperature and potential were the same as for the tensile specimens (Section~2.2). Then, the test samples were instantly put into the TDS machine, and heated from room temperature to 850~\textdegree{}C at three different constant heating rates, which are 5~K/min, 7~K/min, and 10~K/min. A TDS machine assembled by researchers at Aalto University was applied in this study, and the detailed structure and parameters of the machine have been elaborated by Fangnon et~al.~\cite{r37}.

\section{Results and discussion}

\subsection{Mechanical properties and strengthening mechanism}

In this study, the hydrogen embrittlement resistance of the material is assessed by calculating the hydrogen embrittlement index (HEI):
\begin{equation}
\mathrm{HEI} = (\varepsilon_{0} - \varepsilon_{\mathrm{H}})/\varepsilon_{0} \times 100\%
\end{equation}
where $\varepsilon_{0}$ and $\varepsilon_{\mathrm{H}}$ are the total elongations of materials without and with HC, respectively. As shown in Fig.~2a, the 316plus shows a lower HEI (2.2~\textpm{}~1.0\%) than 316L (9.7~\textpm{}~3.1\%) after HC. Welch’s t-test gives $p$ = 0.03 for the loss of 316L, $p$ = 0.04 for that of 316plus and $p$ = 0.04 for the difference between the two steels ($n$ = 3). In addition, the ultimate tensile strength (UTS) of 316plus (764.6~\textpm{}~0.5~MPa) is much higher than that of 316L (643.5~\textpm{}~0.4~MPa) in the uncharged condition, and also after HC (Table~2). Hydrogen charging did not change the uniform elongation of 316plus (38.5~\textpm{}~0.3\% against 38.7~\textpm{}~0.1\%, Table~2), so its loss of elongation arises after the onset of necking. The uniform elongation of 316L was lower in all three charged specimens (45.6~\textpm{}~1.9\% against 49.5~\textpm{}~0.1\%), so part of its loss may arise before necking. The intersection of the true stress--strain and strain hardening rate curves marks the onset of necking for all samples, according to the Considère criterion (Fig.~2b) \cite{r44}.

\begin{figure*}[!tb]
\centering
\includegraphics[width=\textwidth]{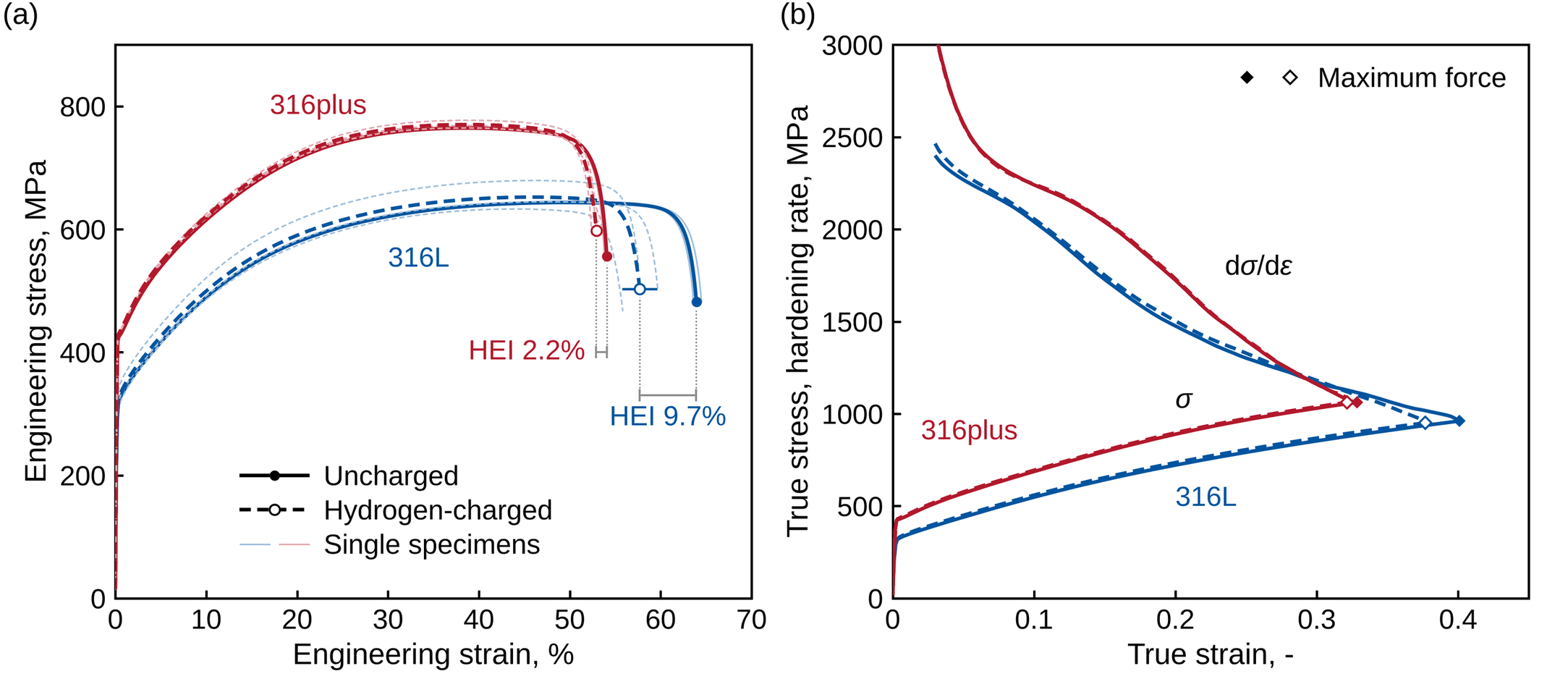}
\caption{Tensile behavior of uncharged and hydrogen-charged 316L and 316plus. (a) Engineering stress--strain curves, as the mean curve of three specimens per condition, and the HEI between the mean total elongations. (b) True stress $\sigma$ and strain hardening rate $\mathrm{d}\sigma /\mathrm{d}\varepsilon$ up to the maximum force (diamonds).}
\label{fig:2}
\end{figure*}

\begin{table*}[!tb]
\caption{Tensile test results (mean \textpm{} sample standard deviation, $n$ = 3).}
\label{tab:2}
\centering
\begin{tabular*}{0.82\textwidth}{@{\extracolsep{\fill}}lcccc@{}}
\toprule
 & \multicolumn{2}{c}{316L} & \multicolumn{2}{c}{316plus} \\
\cmidrule(lr){2-3}\cmidrule(l){4-5}
 & Uncharged & Charged & Uncharged & Charged \\
\midrule
Yield strength (MPa) & 318.3 \textpm{} 2.0 & 345.6 \textpm{} 11.0 & 436.6 \textpm{} 0.6 & 433.3 \textpm{} 5.0 \\
Ultimate tensile strength (MPa) & 643.5 \textpm{} 0.4 & 652.3 \textpm{} 24.0 & 764.6 \textpm{} 0.5 & 770.2 \textpm{} 6.4 \\
Uniform elongation (\%) & 49.5 \textpm{} 0.1 & 45.6 \textpm{} 1.9 & 38.7 \textpm{} 0.1 & 38.5 \textpm{} 0.3 \\
Total elongation (\%) & 63.9 \textpm{} 0.4 & 57.7 \textpm{} 2.0 & 54.1 \textpm{} 0.2 & 52.9 \textpm{} 0.5 \\
\bottomrule
\end{tabular*}
\end{table*}

The yield strength of 316plus exceeds that of 316L by 118~MPa (Table~2), and finer grains, more solute and more dislocations can contribute to this increase. Twin boundaries were observed in both 316L and 316plus, as shown in Fig.~3. The 316plus exhibited a finer grain size, with an area-weighted mean diameter of 10.9~\textmu{}m against 17.6~\textmu{}m after merging twin boundaries, and a higher twin boundary fraction (Table~3 and Fig.~4d--f). This refinement may be associated with the increased N content, as N segregation at grain boundaries can hinder grain growth \cite{r45,r46}. In addition, the grain size of the annealed sheets also depends on the annealing schedule. According to the Hall--Petch relation, the yield strength ($\sigma_{\mathrm{f}}$) depends on the grain diameter as \cite{r44,r47}:
\begin{equation}
\sigma_{\mathrm{f}} = \sigma_{0} + K_{\mathrm{HP}}/\sqrt{d}
\end{equation}
where $\sigma_{0}$ is the friction stress, 181~MPa, $K_{\mathrm{HP}}$ is the Hall--Petch coefficient, 267~MPa \textmu{}m\textsuperscript{1/2}, and $d$ is the area-weighted mean grain diameter in \textmu{}m (Table~3). Therefore, the $\sigma_{\mathrm{f}}$ of 316plus is 17~MPa higher than that of 316L, which is the share of grain refinement in the measured difference of 118~MPa.

\begin{figure*}[!tb]
\centering
\includegraphics[width=\textwidth]{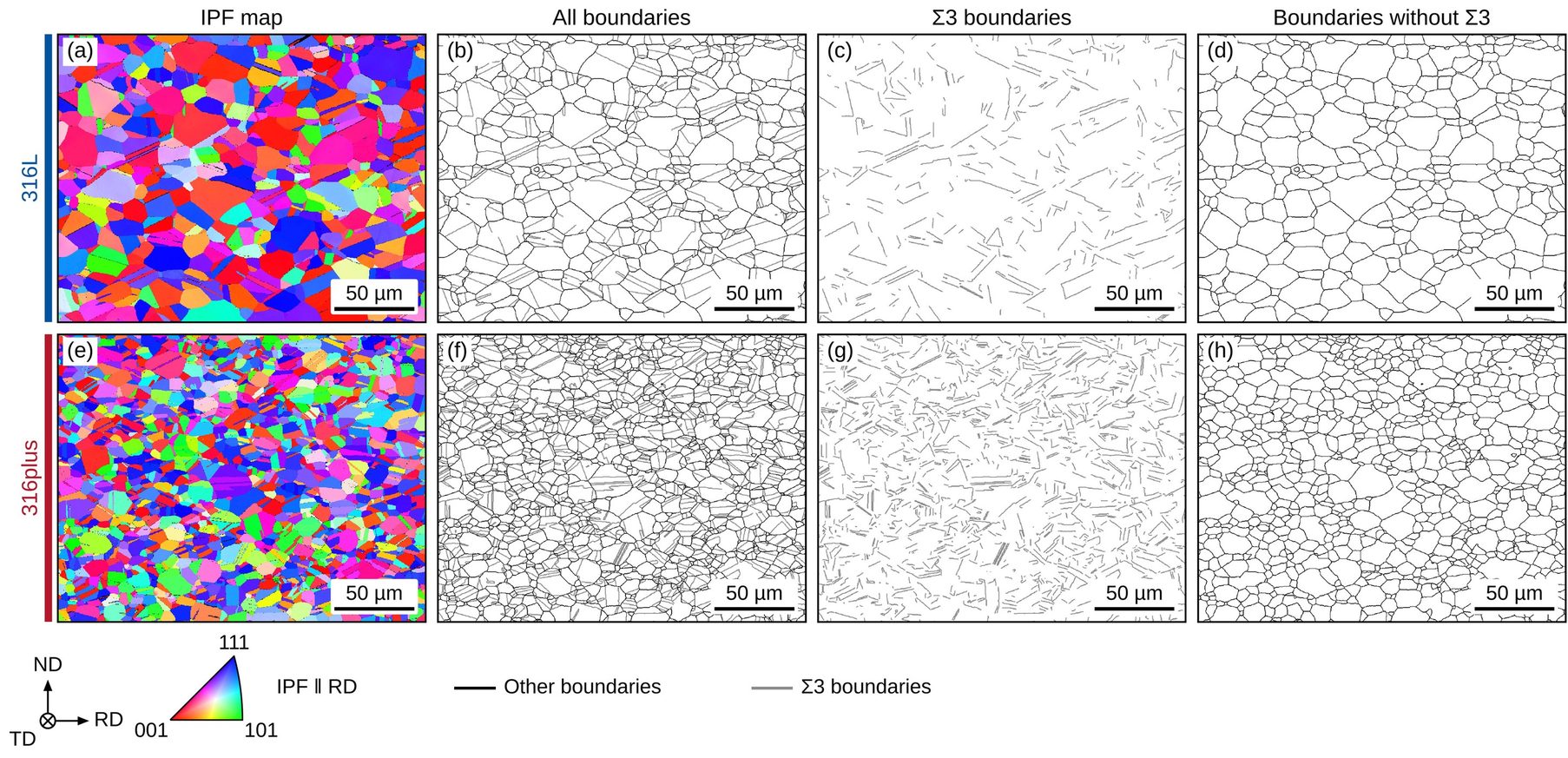}
\caption{EBSD maps of the undeformed sheets of 316L (a--d) and 316plus (e--h) in the RD--ND section. (a, e) Inverse pole figure (IPF) maps along RD, (b, f) all boundaries with \textSigma{}3 boundaries in gray, (c, g) \textSigma{}3 boundaries only and (d, h) boundaries without \textSigma{}3. Boundaries have misorientations above 5\textdegree{}, and \textSigma{}3 boundaries lie within 5\textdegree{} of 60\textdegree{} about $\langle$111$\rangle$.}
\label{fig:3}
\end{figure*}

\begin{table}[t]
\caption{Grain and boundary statistics of the undeformed sheets from Fig.~3 and Fig.~4.}
\label{tab:3}
\centering
\small
\begin{tabular*}{\columnwidth}{@{\extracolsep{\fill}}lcc@{}}
\toprule
 & 316L & 316plus \\
\midrule
Area-weighted mean grain diameter (\textmu{}m) & 17.6 & 10.9 \\
Fraction of \textSigma{}3 boundaries (\%) & 38.3 & 46.6 \\
Mean kernel average misorientation (\textdegree{}) & 0.23 & 0.27 \\
\bottomrule
\end{tabular*}
\end{table}

Solid solution strengthening ($\sigma_{\mathrm{SS}}$) also contributes significantly to the higher strength of 316plus compared with 316L. Its contribution is commonly expressed as \cite{r48}:
\begin{equation}
\sigma_{\mathrm{SS}} = \sum_{\mathrm{X}} K_{\mathrm{X}} w_{\mathrm{X}}
\end{equation}
where $K_{\mathrm{X}}$ is the strengthening coefficient of element X and $w_{\mathrm{X}}$ is its content in wt.\% (Table~1). With the coefficients of Eliasson and Sandström \cite{r49} (Table~4), the $\sigma_{\mathrm{SS}}$ of 316plus is 107.4~MPa higher than that of 316L. N plays a dominant role in strengthening, with an effect that outweighs the combined contributions of increased Mn content and decreased Ni content, as shown in Table~4. The coefficients of Odnobokova et~al.~\cite{r48} give a smaller difference, 61~MPa, but nitrogen dominates in both sets. Therefore, the improvement in strength should be primarily attributed to the solid solution improved by chemical composition modification and grain refinement in 316plus.

\begin{table*}[!tb]
\caption{Solid solution strengthening coefficients $K_{\mathrm{X}}$ \cite{r49} and element contributions for 316L and 316plus.}
\label{tab:4}
\centering
\begin{tabular*}{0.82\textwidth}{@{\extracolsep{\fill}}lrrrrrrrr@{}}
\toprule
 & C & N & Si & Mn & Cr & Mo & Ni & Sum \\
\midrule
$K_{\mathrm{X}}$ (MPa per wt.\%) & 680 & 800 & 23 & \textminus{}1.5 & 1 & 3 & 5 & -- \\
316L (MPa) & 8.2 & 31.2 & 14.1 & \textminus{}1.4 & 17.2 & 6.0 & 47.2 & 122.4 \\
316plus (MPa) & 6.8 & 152.0 & 10.4 & \textminus{}2.6 & 20.2 & 1.7 & 41.2 & 229.8 \\
Difference (MPa) & \textminus{}1.4 & 120.8 & \textminus{}3.7 & \textminus{}1.2 & 3.1 & \textminus{}4.3 & \textminus{}6.0 & 107.4 \\
\bottomrule
\end{tabular*}
\end{table*}

In contrast, the contribution of dislocations ($\sigma_{\mathrm{DS}}$) is less important in explaining the strength difference between the two steels. The dislocation strengthening $\sigma_{\mathrm{DS}}$ of austenitic stainless steels can be expressed as \cite{r48}:
\begin{gather}
\sigma_{\mathrm{DS}} = M\alpha G b\sqrt{\rho} \\
\rho = \frac{2\theta_{\mathrm{KAM}}}{u b}
\end{gather}
where $M$ (3.06) is the Taylor factor for 316L, $\alpha$ (0.2) is the dislocation interaction constant, $G$ (77~GPa) is the shear modulus, $b$ (2.55~$\times$~10\textsuperscript{\textminus{}10}~m) is the Burgers vector, $u$ (0.3~\textmu{}m) is the step size of the EBSD maps of the undeformed sheets, $\theta_{\mathrm{KAM}}$ is the average KAM value in radians (Fig.~4c), and $\rho$ is the density of geometrically necessary dislocations. The $\sigma_{\mathrm{DS}}$ of 316plus is about 10~MPa higher than that of 316L, which is small, especially since both mean KAM values lie close to the angular resolution of EBSD. Solid solution strengthening and grain refinement together give about 80 to 125~MPa with the two coefficient sets, which brackets the measured difference in yield strength of 118~MPa. Because higher strength usually raises the hydrogen susceptibility of steels (Section~3.5), the lower HEI of the stronger 316plus needs another explanation, and a lower hydrogen uptake is the first candidate.

\begin{figure*}[!tb]
\centering
\includegraphics[width=\textwidth]{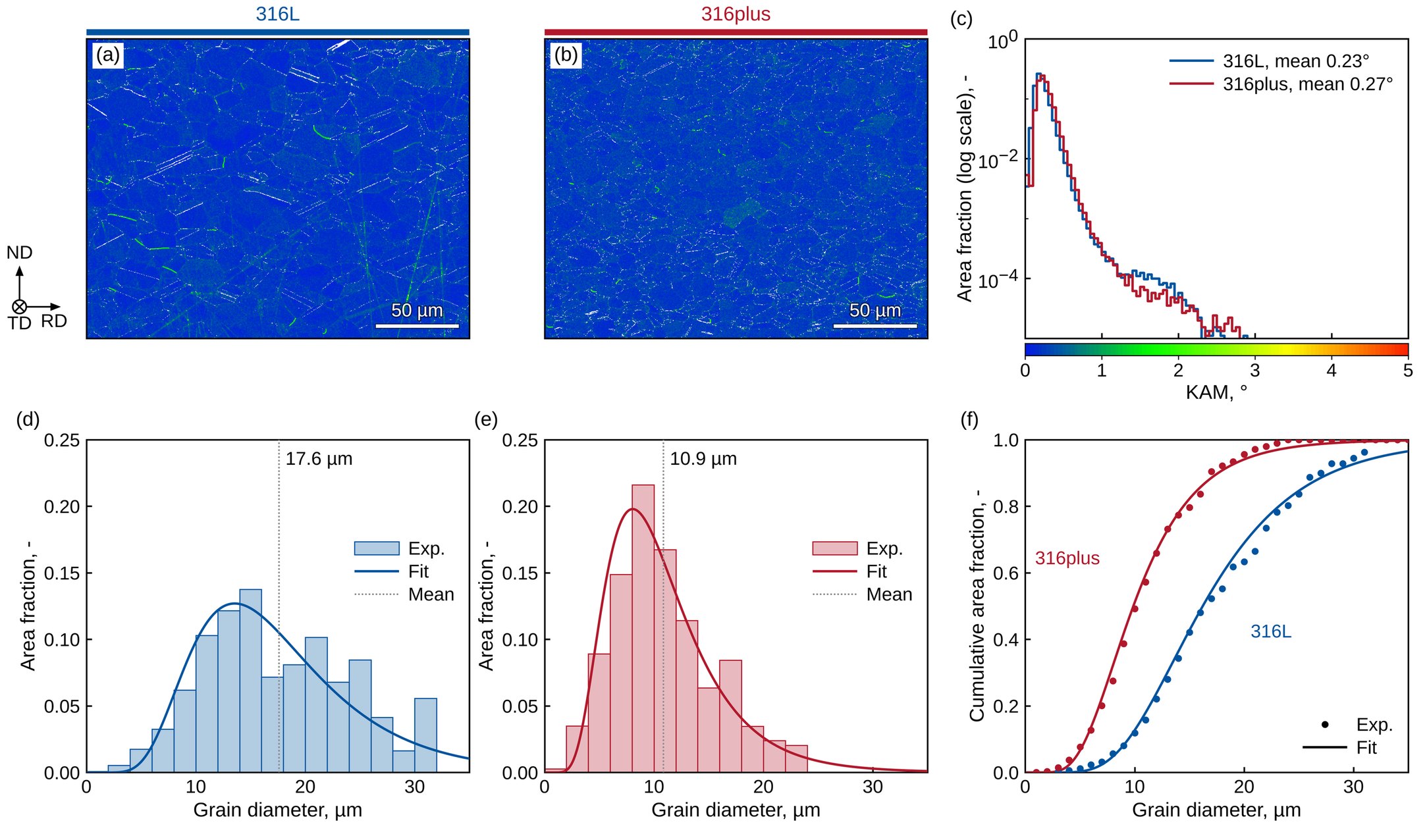}
\caption{Microstructure statistics of the undeformed sheets from the maps of Fig.~3. (a, b) KAM maps of 316L and 316plus and (c) the KAM distributions with their mean values. (d, e) Area-weighted grain size distributions after merging twin boundaries, with log-normal fits, and (f) cumulative area fractions. Dotted lines mark the area-weighted mean diameters of Table~3.}
\label{fig:4}
\end{figure*}

\subsection{TDS results and analysis}

Interestingly, although 316plus loses less elongation, the TDS results reveal about twice as much hydrogen in 316plus (68.39~\textpm{}~6.95~wppm) as in 316L (31.12~\textpm{}~4.19~wppm), as depicted in Fig.~5. The apparent activation energy $E_{\mathrm{a}}$ of hydrogen desorption can be calculated using the Kissinger method. The equation can be expressed as \cite{r50}:
\begin{equation}
\ln\left( \frac{\beta}{T_{\mathrm{m}}^{2}} \right) = -\frac{E_{\mathrm{a}}}{R T_{\mathrm{m}}} + \ln\left( \frac{A R}{E_{\mathrm{a}}} \right)
\end{equation}
where $\beta$ is the heating rate, $T_{\mathrm{m}}$ is the peak temperature, in K, of the desorption signal at each heating rate, $A$ is the pre-exponential factor, and $R$ is the universal gas constant, 8.314~J/(mol~K). The slope $k$ of $\ln(\beta/T_{\mathrm{m}}^{2})$ against $1/{T}_{\mathrm{m}}$ (Fig.~5c) is obtained by linear fitting, and the activation energy follows as \cite{r50}:
\begin{equation}
E_{\mathrm{a}} = -kR
\end{equation}
\begin{figure*}[!tb]
\centering
\includegraphics[width=\textwidth]{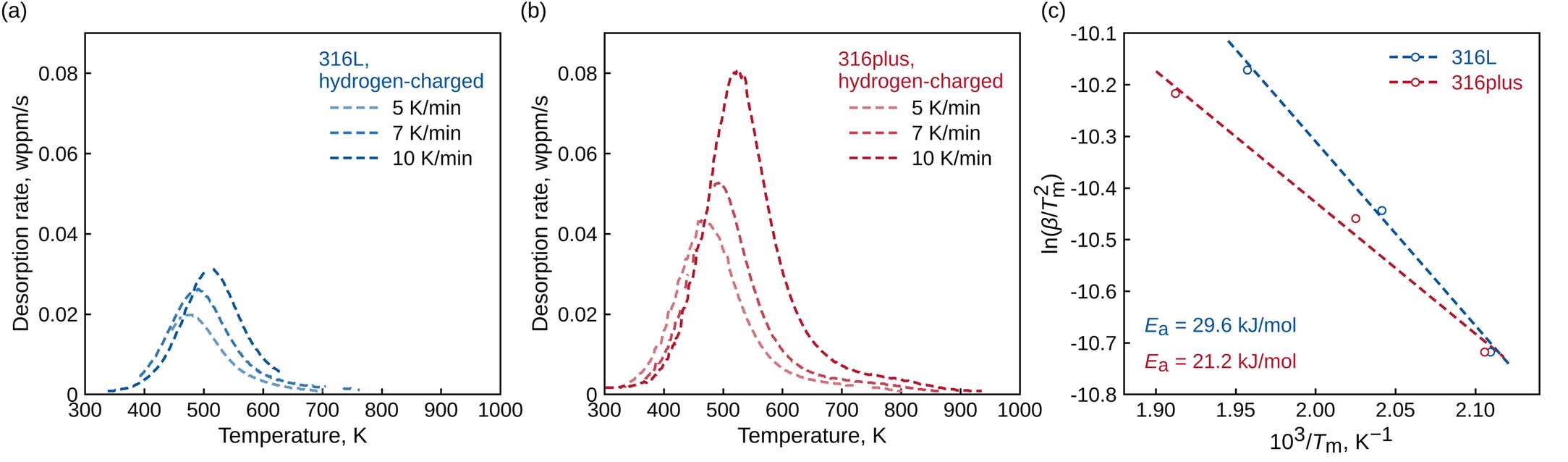}
\caption{Thermal desorption spectra of hydrogen-charged (a) 316L and (b) 316plus at heating rates of 5, 7 and 10~K/min, and (c) the Kissinger plot of the peak temperatures with the apparent activation energies.}
\label{fig:5}
\end{figure*}

A single desorption peak was observed for both alloys, and the apparent activation energies are 29.6~kJ/mol for 316L and 21.2~kJ/mol for 316plus (Fig.~5c). However, the deconvolution of the single peak is difficult. It is also challenging to associate the apparent activation energy with specific hydrogen-trapping sites, consistent with previous studies on 316L \cite{r51,r52}. Both values also lie below the activation energy of hydrogen diffusion in type 316 steels, about 54~kJ/mol \cite{r38}, so the assumptions of the Kissinger analysis are not met, and the difference between the steels is not interpreted. Because hydrogen enters only a surface layer (Section~2.2), the measured contents are averages over a mostly hydrogen-free volume, and they reflect the solubility and the depth profile of the charged layer as much as the density of trapping sites. As the TDS specimens of both steels have the same geometry, the ratio of their contents still compares the uptake of the two steels.

Within this limitation, the higher hydrogen concentration of 316plus may be attributed to the combined effects of grain refinement and changes in alloy composition. First, the higher grain boundary density provides more reversible hydrogen-trapping sites. In nickel, random high-angle grain boundaries act as fast diffusion paths, whereas special boundaries such as \textSigma{}3 trap hydrogen \cite{r53}. The finer grains of 316plus may therefore deepen the charged layer, although its higher \textSigma{}3 fraction (Table~3) works against this. Second, the increased Cr and Mn contents may also contribute. Based on first-principles calculations, Moriyama et~al.~\cite{r31} demonstrated that Cr addition decreases the hydrogen absorption energy while increasing hydrogen occupancy in steel, with a stronger effect than Ni addition. Similar effects were observed by Ogawa et~al. in austenitic steel \cite{r54}. In addition, Mn can cause lattice expansion in Fe alloys, thereby increasing hydrogen mobility and solubility \cite{r32}. These combined effects may increase the hydrogen content in 316plus. Where the hydrogen is trapped can, however, matter more than how much is absorbed. In additively manufactured AlSi10Mg, a eutectic network that traps hydrogen is thought to promote a more homogeneous hydrogen distribution and thereby raise the resistance to HE \cite{r55}. Since 316plus resists HE better although it absorbs more hydrogen, the cause must lie in how the two austenites respond to hydrogen during straining.

\subsection{Fractography and analysis}

For 316L and 316plus, under the uncharged condition, fine dimples are detected on the fracture surface (Fig.~6a, b, e and f). Some elongated voids are also detected on the fracture surface of 316L (Fig.~S1), as in the shear fracture of steels at low stress triaxiality \cite{r56}. Combined with the results in Fig.~2, the fracture mode of 316L should be dimple fracture coupled with shear fracture (Fig.~6a, b), while it is only dimple fracture for the 316plus (Fig.~6e, f). In 316plus, dislocation slip is further restricted due to the grain refinement (Fig.~3 and Table~3) and solid solution strengthening (Table~4), which impedes shear fracture and the formation of elongated voids.

The fractography shows a mixed fracture mode for HC 316L (Fig.~6c, d). Quasi-cleavage surfaces are detected on the fracture surface, indicating that the fracture mode of HC 316L is a ductile fracture mixed with a partially brittle fracture after HC. In addition, an elongated void is detected in the HC 316plus (Fig.~6g, h), indicating a transformation of dimple fracture to dimple fracture coupled with shear fracture under the effect of HC. Similar fracture morphologies were reported by Astafurova et~al. for 316L \cite{r57} and high-nitrogen austenitic steel \cite{r58}, separately; they attributed these features to hydrogen-enhanced dislocation mobility, consistent with the HELP mechanism. Similarly, the elongated void observed in charged 316plus may also be associated with HELP. This mechanism has also been supported by in situ transmission electron microscopy of austenitic steel by Ferreira et~al.~\cite{r59}.

\begin{figure*}[!tb]
\centering
\includegraphics[width=\textwidth]{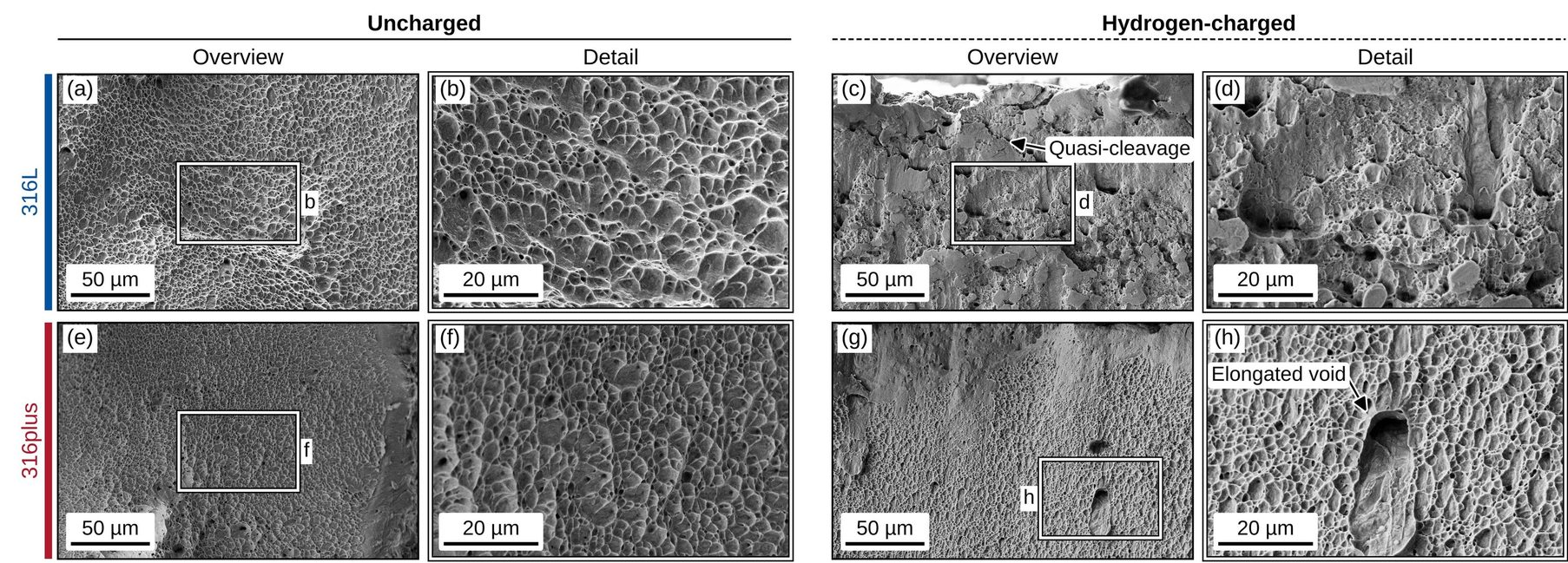}
\caption{Fracture surfaces near the specimen edge of 316L (a--d) and 316plus (e--h), uncharged (a, b, e, f) and hydrogen-charged (c, d, g, h).}
\label{fig:6}
\end{figure*}

As shown in Fig.~7b, c, h and i, edge cracks appeared in fractured samples under the influence of hydrogen, which degraded the mechanical properties of both materials. The distribution of edge cracks in three specimens per steel is shown in Fig.~S2, with the analyzed region extending 1550~\textmu{}m from the fracture surface. The average edge-crack length was 23.9~\textpm{}~1.8~\textmu{}m in 316L and 13.5~\textpm{}~1.9~\textmu{}m in 316plus. The average number of edge cracks was 27.7~\textpm{}~2.4 in 316L and 18.0~\textpm{}~2.9 in 316plus. This result implies a higher susceptibility of 316L to hydrogen-assisted cracking. The mean crack lengths are of the order of the depth of the charged surface layer (Section~2.2), which suggests that the cracks initiate and grow mainly within this layer. Fig.~7d--f and j--l show the secondary electron (SE) images and EBSD maps around the edge crack area for hydrogen-charged 316L and 316plus. Interestingly, the edge crack of 316L is mainly surrounded by the BCC/BCT phases, while the FCC phases mainly surround that of 316plus. Although the local strain reduced the index quality of EBSD results, this observation still implies that the lower hydrogen resistance of 316L could be related to those BCC/BCT phases. In 316L, the edge crack runs inside a band of fine BCC/BCT phase across refined grains (Fig.~7d--f), so its path does not follow the austenite grain boundaries in this field. In Fig.~7d and j, the crack tip is sharp in 316L and blunt in 316plus. The hydrogen-charged specimens of both steels fractured with less thinning of the neck than the uncharged ones (Fig.~7a, b, g and h).

\begin{figure*}[!tb]
\centering
\includegraphics[width=\textwidth]{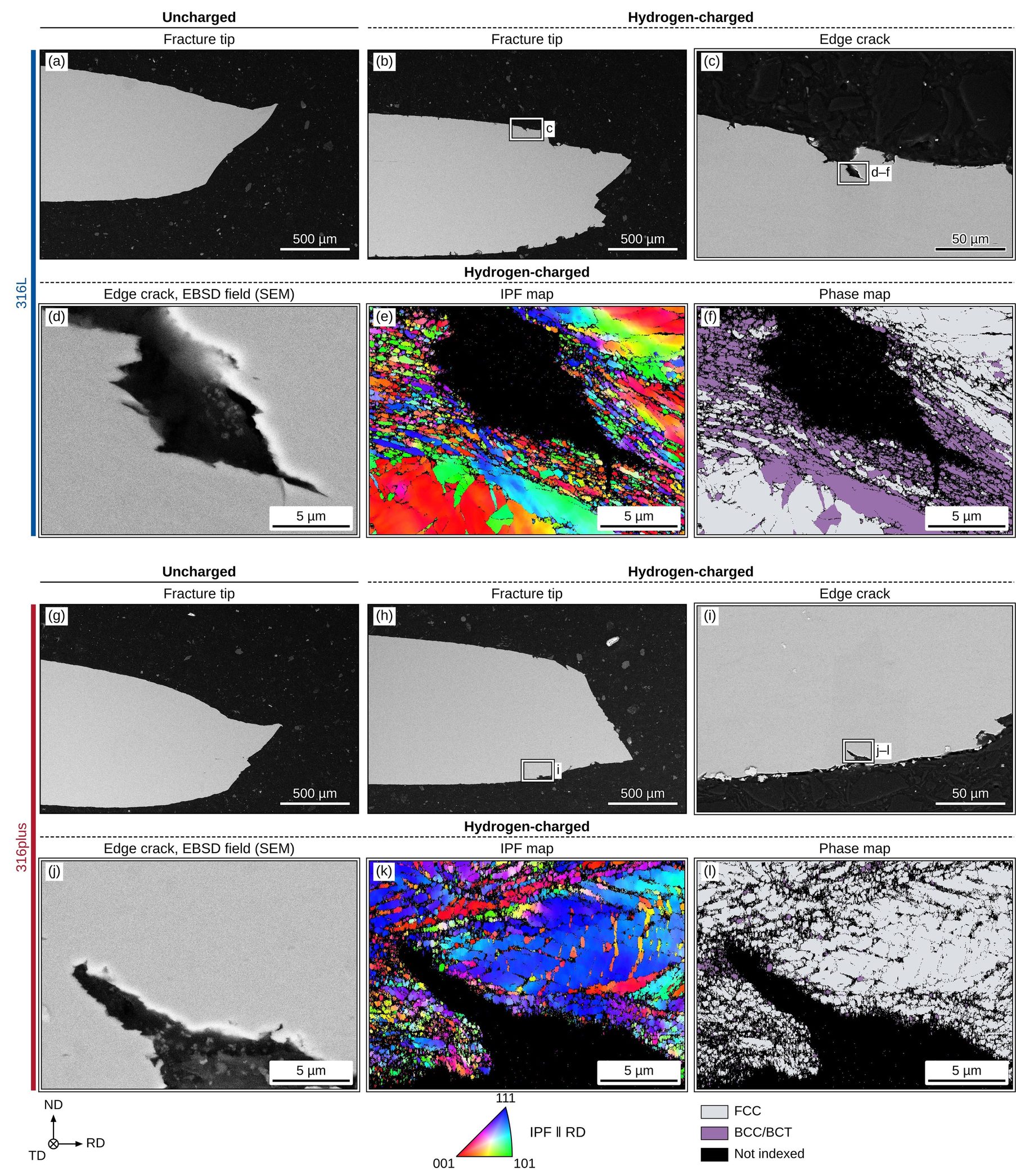}
\caption{Edge cracks in the RD--ND section of 316L (a--f) and 316plus (g--l). (a, g) Uncharged and (b, h) hydrogen-charged specimens near the fracture (SE, 50$\times$) and (c, i) the framed edge crack (500$\times$). (d, j) SE image, (e, k) IPF map along RD and (f, l) phase map of the framed EBSD field (3000$\times$).}
\label{fig:7}
\end{figure*}

The BCC/BCT phase also exists in the original samples (Fig.~S3). Both 316L and 316plus steels were solution annealed after cold rolling, which reverts strain-induced martensite. Therefore, the BCC/BCT phase should be \textdelta{}-ferrite. Fig.~S4 and Supplementary Table~1 illustrate the BCC/BCT phase fraction of the fractured samples in different areas via ferrite scope with magnetic measurements. After deformation, the fraction of BCC/BCT phases in fractured 316plus slightly increased, while much more BCC/BCT phase was detected in the fractured 316L, especially in areas close to the fracture. Those newly generated BCC/BCT phases should be \textalpha{}$^{\prime}$-martensite formed by phase transformation. Farther from the fracture, at 15 and 20~mm, 316L still reads 1.9 to 2.2~wt.\%, about five times its undeformed value, so \textalpha{}$^{\prime}$-martensite forms also during uniform deformation (Supplementary Table~1). These results indicated a much better phase transformation resistance of 316plus. Previous literature \cite{r60,r61,r62} has demonstrated that \textdelta{}-ferrite with a fraction lower than 10\% would play a negligible role in the HE resistance of austenitic stainless steels. Revealed by ferrite scope, the \textdelta{}-ferrite fraction of base materials is much less than 10\% (0.408~wt.\% for 316L and 0.255~wt.\% for 316plus), as shown in Fig.~S4. Thus, the \textalpha{}$^{\prime}$-martensite generated by phase transformation should be the main factor that caused more severe HE in 316L than 316plus. This result also indicates that the alloy composition of 316plus stabilizes its austenite. The degradation of HE resistance caused by \textalpha{}$^{\prime}$-martensite can be attributed to the much higher diffusivity of \textalpha{}$^{\prime}$-martensite than that of austenite \cite{r60}. Hydrogen is therefore more likely to accumulate in \textalpha{}$^{\prime}$-martensite and at the \textalpha{}$^{\prime}$/austenite interface \cite{r60}, accelerating the HEDE process and crack propagation in this area. The \textalpha{}$^{\prime}$-martensite is inherently more brittle than the austenitic matrix and thus more prone to fracture during deformation.

\begin{figure*}[!tb]
\centering
\includegraphics[width=\textwidth]{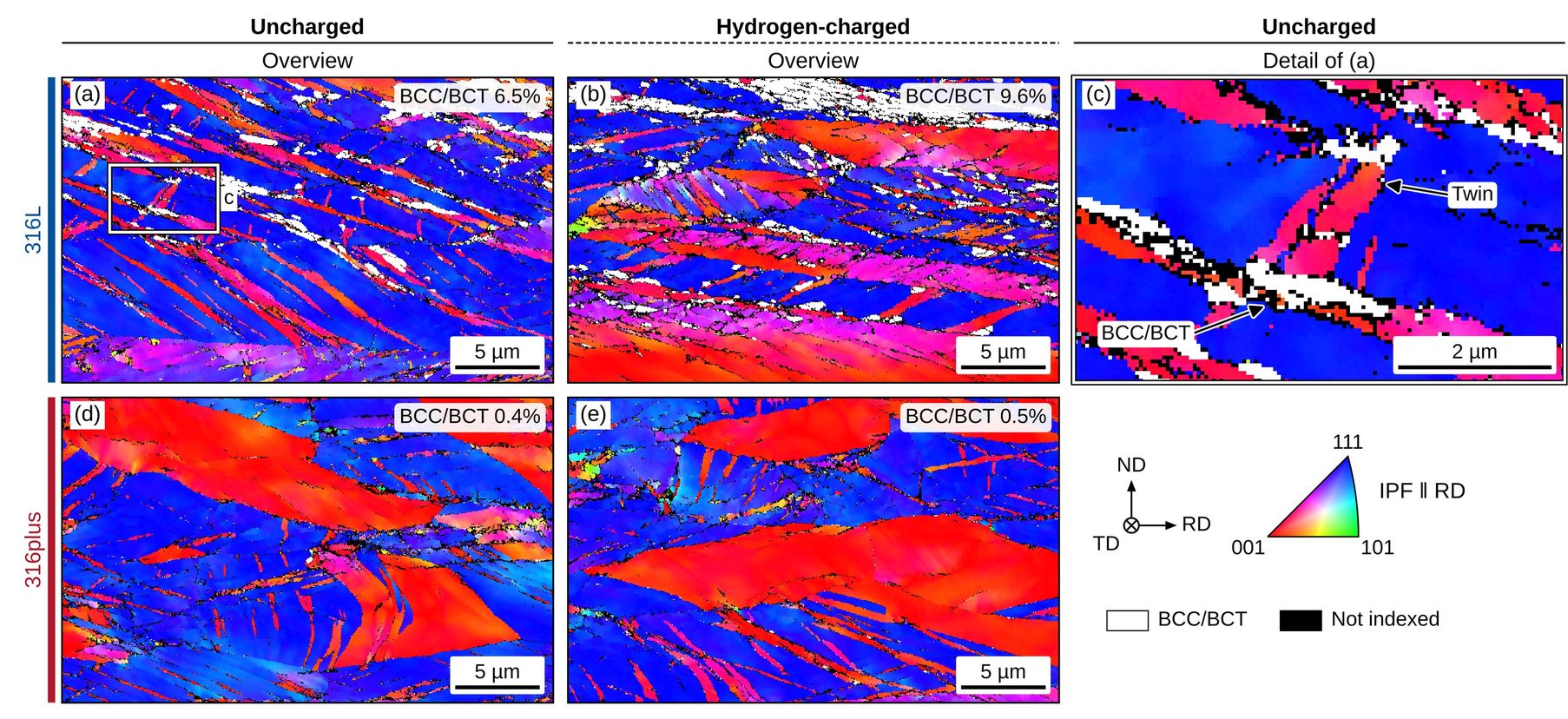}
\caption{IPF maps along RD of the necked region, about 1.5~mm from the fracture, of (a) uncharged and (b) hydrogen-charged 316L, (c) a detail of (a), and (d) uncharged and (e) hydrogen-charged 316plus.}
\label{fig:8}
\end{figure*}

To further elucidate the underlying mechanism, EBSD images were obtained from the necked region of the fractured samples, about 1.5~mm from the fracture (Fig.~1d), as shown in Fig.~8. A preferential $\langle$001$\rangle$ orientation of deformation twins was observed in all materials. In both charged and uncharged 316L samples, \textalpha{}$^{\prime}$-martensite was observed within the deformation twins and at the intersections of twin boundaries (Figs.~8c and 9a, b). Twin intersections are preferred nucleation sites of strain-induced \textalpha{}$^{\prime}$-martensite in austenite with a low stacking fault energy (SFE) \cite{r25,r63}. Hydrogen ingress further reduces the SFE of the matrix \cite{r64}, thereby accelerating the formation of \textalpha{}$^{\prime}$-martensite. Consistent with this, more BCC/BCT phase was observed in the hydrogen-charged 316L samples (9.6\% of the scanned area) compared to the uncharged ones (6.5\%), partially covering the existing deformation twins \cite{r65}. Given the low \textdelta{}-ferrite content in the original 316L (0.408~wt.\%, Fig.~S4), most of the observed BCC/BCT phase should be \textalpha{}$^{\prime}$-martensite. In contrast, only a small amount of BCC/BCT phase was detected in the fractured samples of 316plus (0.4\% for uncharged 316plus, and 0.5\% for charged 316plus), suggesting limited \textalpha{}$^{\prime}$-martensite formation during deformation. The deformation twin boundaries were identified and extracted using the MTEX toolbox, as shown in Fig.~9. A lower length of deformation twin boundaries per scanned area was observed in 316plus than in 316L, both in the hydrogen-charged and uncharged states (Fig.~9e). Hydrogen charging lowered this length by about 5\% in both steels. According to an empirical formula, the SFE of the matrix can be estimated from its chemical composition, with alloying elements expressed in wt.\% as \cite{r66,r67}:
\begin{equation}
\begin{split}
\mathrm{SFE} = {} & 5.53 + 1.4w_{\mathrm{Ni}} - 0.16w_{\mathrm{Cr}} \\
& + 17.1w_{\mathrm{N}} + 0.72w_{\mathrm{Mn}}
\end{split}
\end{equation}
where SFE is in mJ/m\textsuperscript{2} and $w_{\mathrm{X}}$ is the content of element X in wt.\%. The calculated SFE is 18.3~mJ/m\textsuperscript{2} for 316plus and 17.3~mJ/m\textsuperscript{2} for 316L. This difference is small compared with the scatter between empirical correlations, which do not agree even on the sign of the nitrogen effect. Schramm and Reed \cite{r68} concluded that nitrogen lowers the SFE, and their correlation, which has no nitrogen term, predicts a lower SFE for 316plus than for 316L through its lower nickel and molybdenum contents. Nitrogen also lowered the SFE of Fe-21Cr-6Ni-9Mn steels in the measurements of Stoltz and Vander Sande \cite{r69}. Both steels twin, and a lower SFE of 316plus would favor more twinning, so the SFE does not explain the lower density of deformation twins in 316plus. Fine grains suppress deformation twinning in FCC metals \cite{r70}, which leaves fewer twin intersections for \textalpha{}$^{\prime}$-martensite nucleation \cite{r63} and may improve the HE resistance of 316plus. However, fewer twins explain only a small part of the difference. The twin boundary length per area of 316plus is about 60\% of that of 316L, but its BCC/BCT fraction is only about 6\% of it (Fig.~9e), so per unit twin length 316plus transforms about one tenth as much. On the other hand, the increased N content acts through mechanisms beyond its effect on SFE. Experiments and simulations \cite{r71,r72} have shown that the strong affinity between N and Cr promotes the formation of short-range ordering Cr--N in the matrix, which affects not only the SFE but also dislocation slip behaviors, e.g., promoting dislocation planar slip. The increased Cr content may enhance this effect. Planar slip has, however, also been linked to hydrogen-assisted failure of nitrogen-alloyed austenitic steels \cite{r73,r74}, so this effect may work against 316plus under deep charging. The remaining difference lies in the driving force, which is lower in 316plus, with an $M_{\mathrm{d}30}$ of \textminus{}104~\textdegree{}C against \textminus{}47~\textdegree{}C for 316L (Section~2.1). The SFE and the $M_{\mathrm{d}30}$ act at different steps. The SFE decides the deformation mode, which changes from slip through twinning to \textepsilon{}-martensite as the SFE decreases \cite{r75}. Shear-band intersections, including twin intersections, then provide nucleation sites for \textalpha{}$^{\prime}$-martensite, and the chemical driving force determines how many of these sites transform \cite{r63}. The $M_{\mathrm{d}30}$ is an empirical measure of this driving force and thus of austenite stability. Both steels form twins, but mainly the less stable austenite of 316L transforms at them. Therefore, the more stable austenite of 316plus hardly transformed at its twins, with or without hydrogen, whereas that of 316L did. The higher Mn content adds only a small further stabilization (\textminus{}6.6~\textdegree{}C in $M_{\mathrm{d}30}$, Section~2.1). Li et~al.~\cite{r76} demonstrated through experiments and first-principles simulations that increasing Mn content decreases the absolute value of Gibbs free energy while increasing the critical driving force required for the austenite-to-martensite transformation, thereby stabilizing austenite during tensile deformation. These combined effects are consistent with the higher HE resistance of 316plus despite its lower Ni content. However, the individual contributions of grain refinement, elemental interactions, and SFE to HE resistance remain unclear. These effects should be investigated further in future work.

\begin{figure*}[!tb]
\centering
\includegraphics[width=\textwidth]{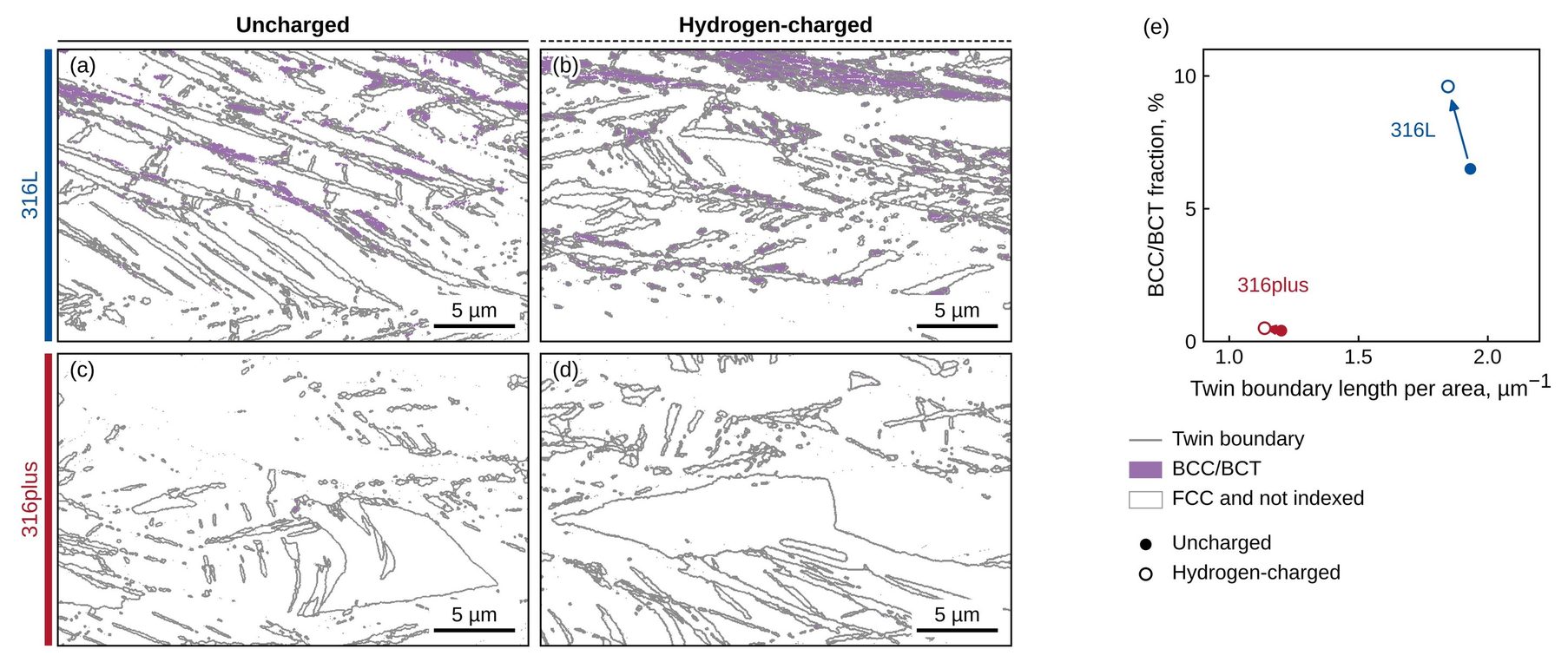}
\caption{Deformation twin boundaries and BCC/BCT phase in the fields of Fig.~8 for (a) uncharged and (b) hydrogen-charged 316L and (c) uncharged and (d) hydrogen-charged 316plus. (e) BCC/BCT fraction against twin boundary length per scanned area, with arrows from the uncharged to the charged state.}
\label{fig:9}
\end{figure*}

\subsection{HE-induced failure mechanism}

Fig.~10 illustrates the proposed fracture mechanisms of 316L and 316plus. In the case of HC 316L, the formation of \textalpha{}$^{\prime}$-martensite in the edge regions is identified as a key factor contributing to premature failure. As discussed previously, a higher volume fraction of \textalpha{}$^{\prime}$-martensite was observed in the edge areas of HC 316L compared to HC 316plus. The fracture of this hydrogen-sensitive and inherently brittle \textalpha{}$^{\prime}$-martensite facilitates crack initiation at the edges, consistent with the HEDE mechanism. The HELP mechanism may also contribute to crack initiation and propagation in 316L, as quasi-cleavage in martensitic steels has been traced to hydrogen-enhanced plasticity that precedes decohesion \cite{r77}, so the fractography alone does not single out one mechanism. In contrast, only limited \textalpha{}$^{\prime}$-martensite formation occurred during the deformation of HC 316plus. As discussed in Section~3.3, hydrogen may still enhance dislocation mobility and induce cracking around the edge area. Consequently, the fracture mode in HC 316plus transitions from pure dimple fracture to a mixed mode combining dimple and shear fracture, which is more consistent with the HELP mechanism. This inference is consistent with the elongated void on the fracture surface of charged 316plus (Fig.~6g, h). The hydrogen-enhanced dislocation mobility discussed in Section~3.3 may concentrate slip in bands ahead of the blunt cracks of 316plus. In the absence of particles, voids can then nucleate where deformation twins meet grain boundaries or other twins, as reviewed by Noell et~al.~\cite{r78}, and the cracks can grow by linking with these voids. The cracks in the charged surface layer may act as imperfections in the neck that trigger the through-thickness shear band earlier, so that the specimen fails with less thinning in the neck. In 316L, these cracks are longer and more numerous (Section~3.3), and they may initiate before necking because \textalpha{}$^{\prime}$-martensite forms during uniform deformation (Fig.~S4), which agrees with its lower uniform elongation (Table~2).

In addition, 316plus exhibited higher hydrogen uptake (68.39~\textpm{}~6.95~wppm) than 316L (31.12~\textpm{}~4.19~wppm), averaged over the specimen and concentrated in the charged surface layer (Section~3.2). However, austenite dissolves much hydrogen and transports it slowly, whereas \textalpha{}$^{\prime}$-martensite has a lower solubility and a much higher diffusivity \cite{r26,r60}. Hydrogen inherited by strain-induced \textalpha{}$^{\prime}$-martensite is therefore supersaturated and mobile, and it can collect at the \textalpha{}$^{\prime}$/austenite interfaces where the edge cracks of 316L run. In the stable austenite of 316plus, the larger hydrogen content is expected to stay dispersed in the lattice and in reversible traps. In the charged surface layer, the hydrogen resistance of the two steels is therefore ranked by the stability of their austenite against strain-induced \textalpha{}$^{\prime}$-martensite, not by the amount of hydrogen absorbed.

\begin{figure*}[tb]
\centering
\includegraphics[width=0.92\textwidth]{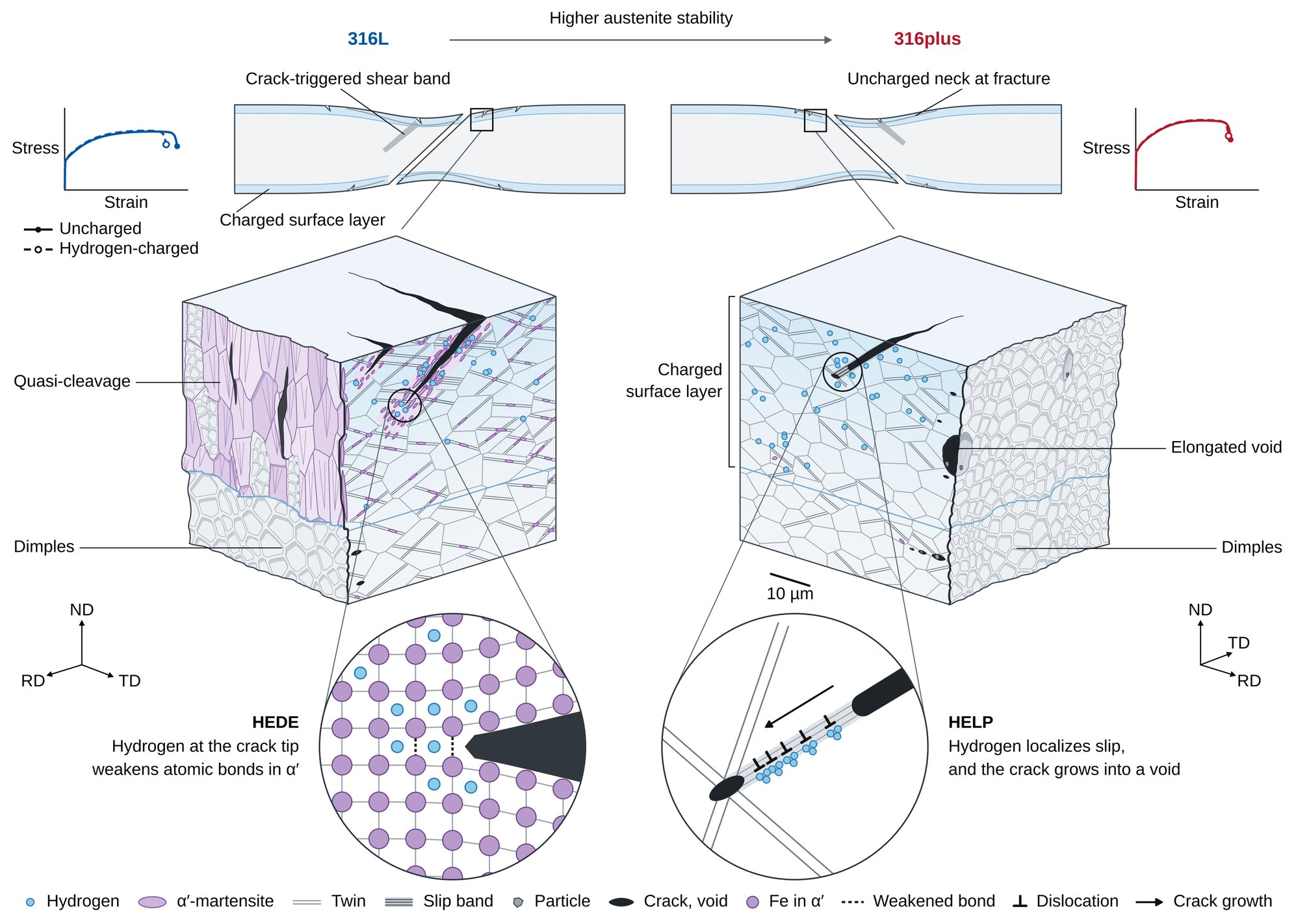}
\caption{Schematic of hydrogen-assisted fracture of 316L (left) and 316plus (right).}
\label{fig:10}
\end{figure*}

The lower $M_{\mathrm{d}30}$ of 316plus is associated with a suppressed phase transformation during deformation and a higher resistance to hydrogen-assisted surface cracking than that of 316L. Despite this, higher austenite stability does not always lead to improved HE resistance, especially when the $M_{\mathrm{d}30}$ values of the compared steels are below \textminus{}80~\textdegree{}C, where phase transformation rarely occurs \cite{r30}. In such cases, other factors (e.g., grain size \cite{r79}) play a more significant role than austenite stability \cite{r30}. However, the $M_{\mathrm{d}30}$ of 316L (\textminus{}47~\textdegree{}C) lies well above \textminus{}80~\textdegree{}C, whereas that of 316plus (\textminus{}104~\textdegree{}C) lies below it, so the two steels straddle this bound. Therefore, the effect of austenite stability in 316L can suppress or outweigh the influence of other microstructural factors on HE resistance. Because 316plus also absorbs about twice as much hydrogen as 316L (Section~3.2), the pair shows that the ranking by stability holds even against a higher hydrogen uptake where the cracks start.

Li et~al.~\cite{r33} charged 316plus for 100~days at 60~\textdegree{}C, which by their estimate loaded about 0.5~mm from each surface of 2~mm specimens. They measured a relative loss of about 21\% in reduction of area at room temperature, although strain-induced martensite stayed at or below 1.3\%. Together with the present results, this suggests two regimes. In the charged surface layer, a stable austenite suppresses martensite-assisted crack initiation, and 316plus cracks less than 316L. Under deep charging, 316plus still loses ductility through mechanisms that do not require martensite.

\subsection{Comparison with literature and implications for\texorpdfstring{\\}{} material selection}

Fig.~11 shows a qualitative comparison between this work and previous studies. Under ex situ charging conditions, the HEI of 316plus lies at the lower end of the values reported for 316L and 304L, although the charging conditions differ. Type 304L was also included for comparison because of its similar chemical composition to 316plus, particularly its Cr and Ni contents. The detailed charging conditions are shown in Supplementary Table~2. Note that the charging solutions and electrochemical parameters used in previous studies differ from those used in the present work. These differences may affect the surface condition or hydrogen behavior during hydrogen charging \cite{r6}. In addition, variations in experimental procedures, such as the time between charging and the tensile test and the surface roughness before HC, may also influence the results, although these factors are often not reported. Except for one study charged at a high current density (Supplementary Table~2), we also excluded research that did not add hydrogen poison into the electrochemical charging solution, which may increase the elongation of 316L after charging \cite{r80}. Despite these limitations, the comparison provides useful information for future studies. Traditionally, there is a strong linkage between high UTS and high hydrogen susceptibility for steel, since stress concentration is more likely to occur in steel with higher strength \cite{r81,r82}. This stress concentration may occur at crack tips, leading to the accumulation of hydrogen and accelerating the fracture process. This conflict between strength and HE resistance impedes applications in various industrial fields \cite{r82}. In the charged surface layer of the present tests, 316plus nevertheless combines a higher strength with less hydrogen-assisted cracking than 316L. Although the total elongation of 316plus is reduced, its enhanced strength enables a reduction in the wall thickness of pipelines and high-pressure hydrogen storage vessels. A rough raw-material estimate at the spot prices of \cite{r83} (Mn 2~USD/kg, Cr 8~USD/kg, Ni 14~USD/kg, and Mo 55~USD/kg) gives about 690~USD per tonne less for 316plus than for 316L, mainly through its lower Mo content. In addition, although 316plus exhibits higher strength and a lower HEI than 316L, its absolute elongation remains considerably lower. Whether it suits long-term service in high-pressure gaseous hydrogen, where hydrogen reaches the bulk, requires tests after deep charging or in high-pressure gas \cite{r33}. Despite this, the research results demonstrate improved performance under the investigated experimental conditions and could provide a basis for further evaluation of the material for industrial applications by replacing expensive Ni and Mo with Cr and N.

\begin{figure*}[!tb]
\centering
\includegraphics[width=0.76\textwidth]{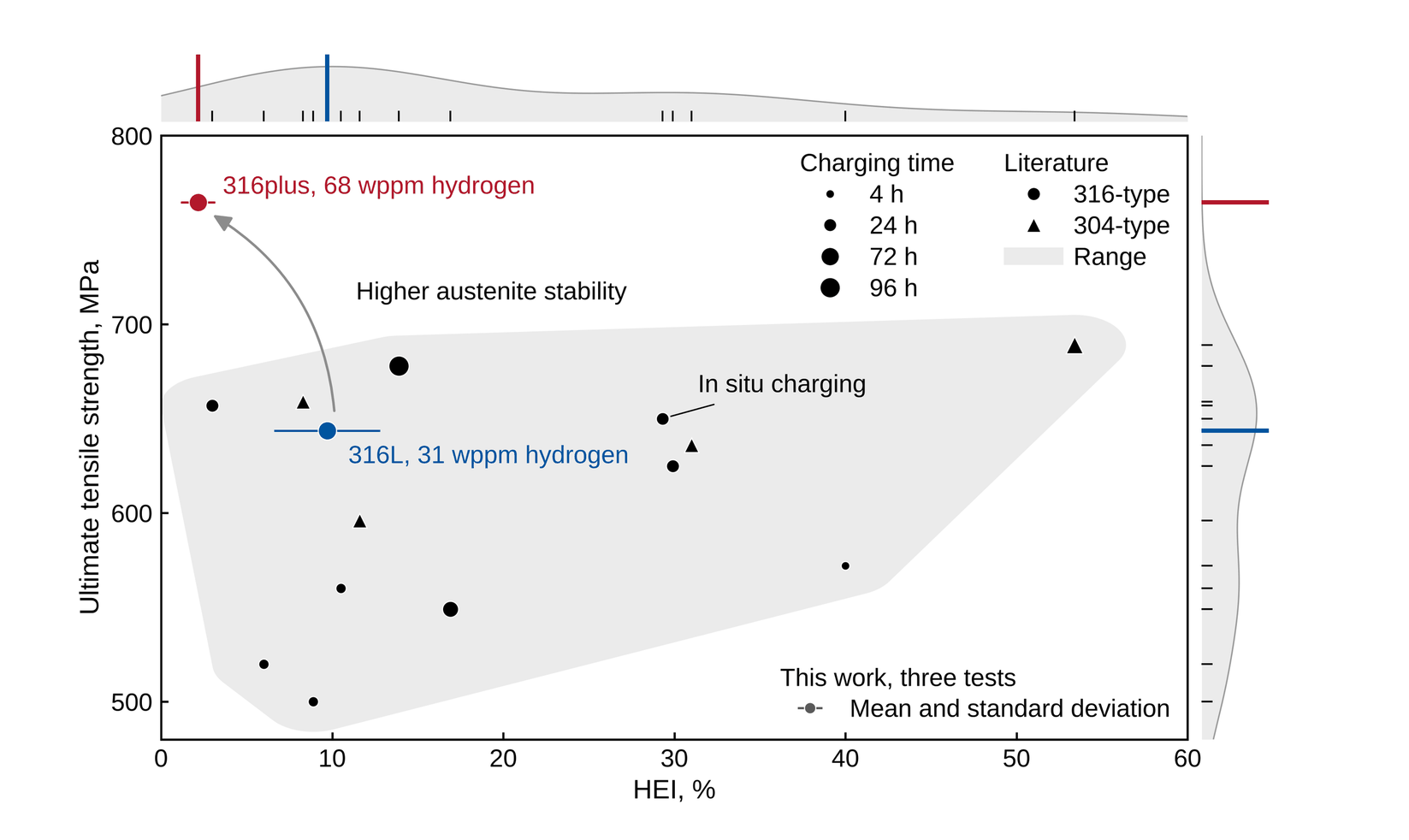}
\caption{Qualitative comparison of the HEI and UTS of this work and of electrochemically charged 316- and 304-type steels (Supplementary Table~2). Marker size gives the charging time, the gray field encloses the literature data, and the margins show their distribution. All materials except the labeled one were charged before the test. Literature: 316L \cite{r18,r28,r51,r84,r85,r86,r87}, 304 and 304L \cite{r60,r88,r89}.}
\label{fig:11}
\end{figure*}

\section{Conclusions}

This study compared the commercial nickel- and molyb\-de\-num-lean grade 316plus with conventional 316L after the same cathodic hydrogen pre-charging of a surface layer. The main conclusions are summarized as follows:

\begin{enumerate}[label=(\arabic*), leftmargin=*, itemsep=2pt]
\item Compared with 316L, 316plus exhibits higher strength, which is primarily attributed to solid solution strengthening and grain refinement, while dislocation strengthening plays a relatively minor role. In addition, grain refinement restricts dislocation slip and suppresses shear fracture in 316plus.
\item Although 316plus is stronger than 316L and absorbs about twice as much hydrogen (68 against 31~wppm), its hydrogen embrittlement index, the relative loss of total elongation, is only 2.2\% against 9.7\%, and it forms fewer and shorter edge cracks. The amount of absorbed hydrogen therefore does not rank the hydrogen resistance of the two steels.
\item The stability of the austenite against \textalpha{}$^{\prime}$-martensite mainly controls the hydrogen resistance. In 316L, the austenite transforms into \textalpha{}$^{\prime}$-martensite, the edge cracks run through martensite-rich regions, and quasi-cleavage points to hydrogen-enhanced decohesion. In 316plus, the austenite hardly transforms, the edge cracks lie in austenite, and the fracture surface points to hydrogen-enhanced localized plasticity.
\item Cracking in \textalpha{}$^{\prime}$-martensite is the more damaging mode because it can act before necking. In 316L, the martensite forms during uniform deformation, its cracks have sharp tips, and the uniform elongation is lower in all three charged specimens. In 316plus, the cracks blunt in the austenite, and the elongation is lost only after necking. Hydrogen thus does much less harm in stable austenite than in \textalpha{}$^{\prime}$-martensite, where it becomes supersaturated and mobile, and the larger uptake of 316plus does not lead to a larger loss of ductility.
\item The austenite of 316plus transforms less mainly because its driving force for \textalpha{}$^{\prime}$-martensite formation is lower, as its $M_{\mathrm{d}30}$ temperature of \textminus{}104~\textdegree{}C against \textminus{}47~\textdegree{}C for 316L shows, and only to a small extent because it twins less. In 316L, \textalpha{}$^{\prime}$-martensite forms within the twins and at their intersections, but per unit twin length 316plus transforms only about one tenth as much. The stacking fault energies estimated here, 18.3~mJ/m\textsuperscript{2} for 316plus and 17.3~mJ/m\textsuperscript{2} for 316L, are too close to explain the difference.
\item Since nitrogen and chromium provide this stability in place of nickel and molybdenum, a lean grade can be stronger, more resistant to hydrogen, and cheaper at the same time, as 316plus shows with estimated raw-material costs about 690~USD per tonne below those of 316L. Austenite stability, rather than a low hydrogen uptake, is a design criterion for such grades.
\end{enumerate}

As an outlook, longer charging through the full thickness and in situ tests on both steels are the next steps to verify the ranking by austenite stability under deep charging.

\section*{CRediT authorship contribution statement}

Shengzhao Yang: Formal analysis, Investigation, Software, Validation, Visualization, Writing -- original draft. Lu Song: Investigation, Methodology, Supervision, Writing -- review \& editing. Sudharsanan Sundaram: Methodology, Supervision, Writing -- review \& editing. Maria Santos Silva: Investigation, Methodology, Resources. Junhe Lian: Conceptualization, Funding acquisition, Methodology, Project administration, Supervision, Writing -- review \& editing.

\section*{Declaration of competing interest}

The authors declare that they have no known competing financial interests or personal relationships that could have appeared to influence the work reported in this paper.

\section*{Data availability}

Data will be made available on request.

\section*{Declaration of generative AI in scientific writing}

During the preparation of this work, the authors used generative AI to improve the readability and language. After using this tool, the authors reviewed and edited the content as needed and took full responsibility for the content of the publication.

\section*{Acknowledgements}

The funding from the Technology Industries of Finland Centennial Foundation and Jane and Aatos Erkko Foundation via the “Future Makers Lian” Funding Program is acknowledged (project No. 2617). The authors thank Timo Manninen (Outokumpu Stainless Oy) for providing the 316L and 316plus sheets.

\phantomsection\pdfbookmark[1]{References}{refs}

\clearpage
\onecolumn
\setcounter{figure}{0}
\setcounter{table}{0}
\renewcommand{\thefigure}{S\arabic{figure}}
\renewcommand{\thetable}{\arabic{table}}
\captionsetup[table]{name=Supplementary Table}
\phantomsection\pdfbookmark[1]{Supplementary Materials}{supp}
\section*{Supplementary Materials}
\begin{figure}[H]
\centering
\includegraphics[width=15.5cm]{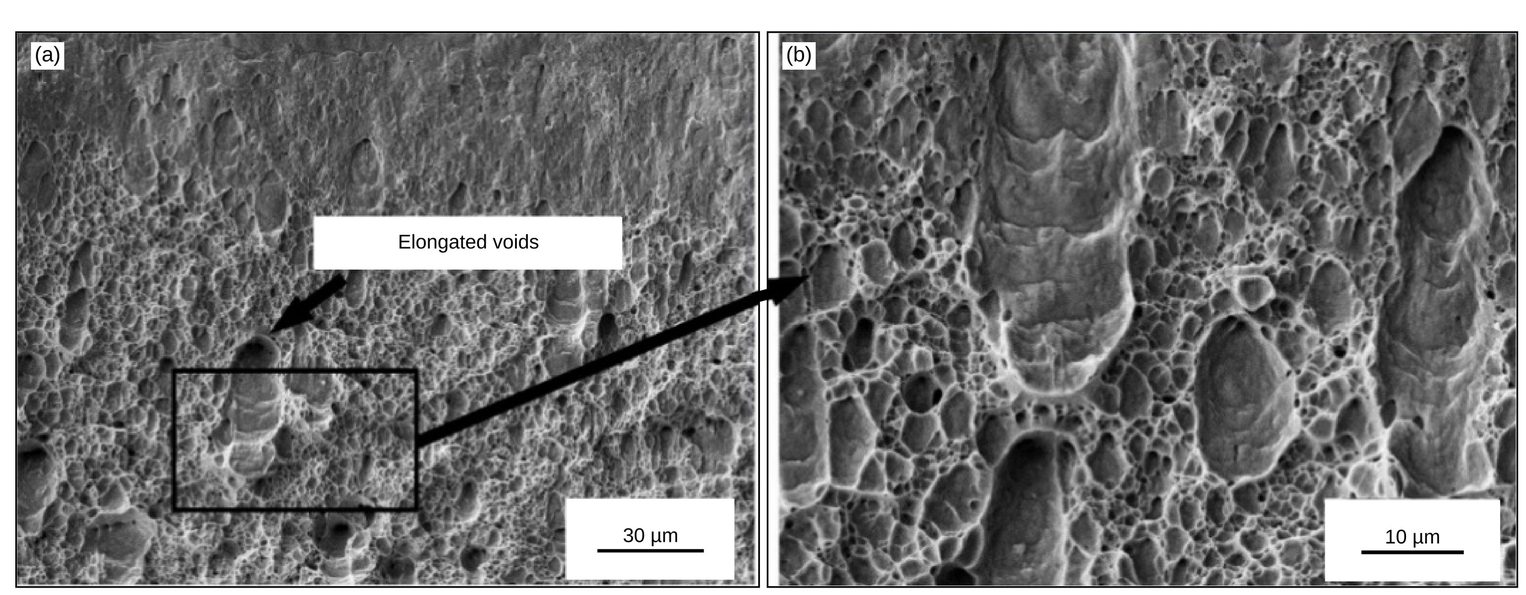}
\caption{Elongated voids in the edge area of the fracture surface for 316L. (a) Overview, with the frame marking the region of (b), and (b) detail of the elongated voids between fine dimples.}
\end{figure}
\begin{figure}[H]
\centering
\includegraphics[width=13.5cm]{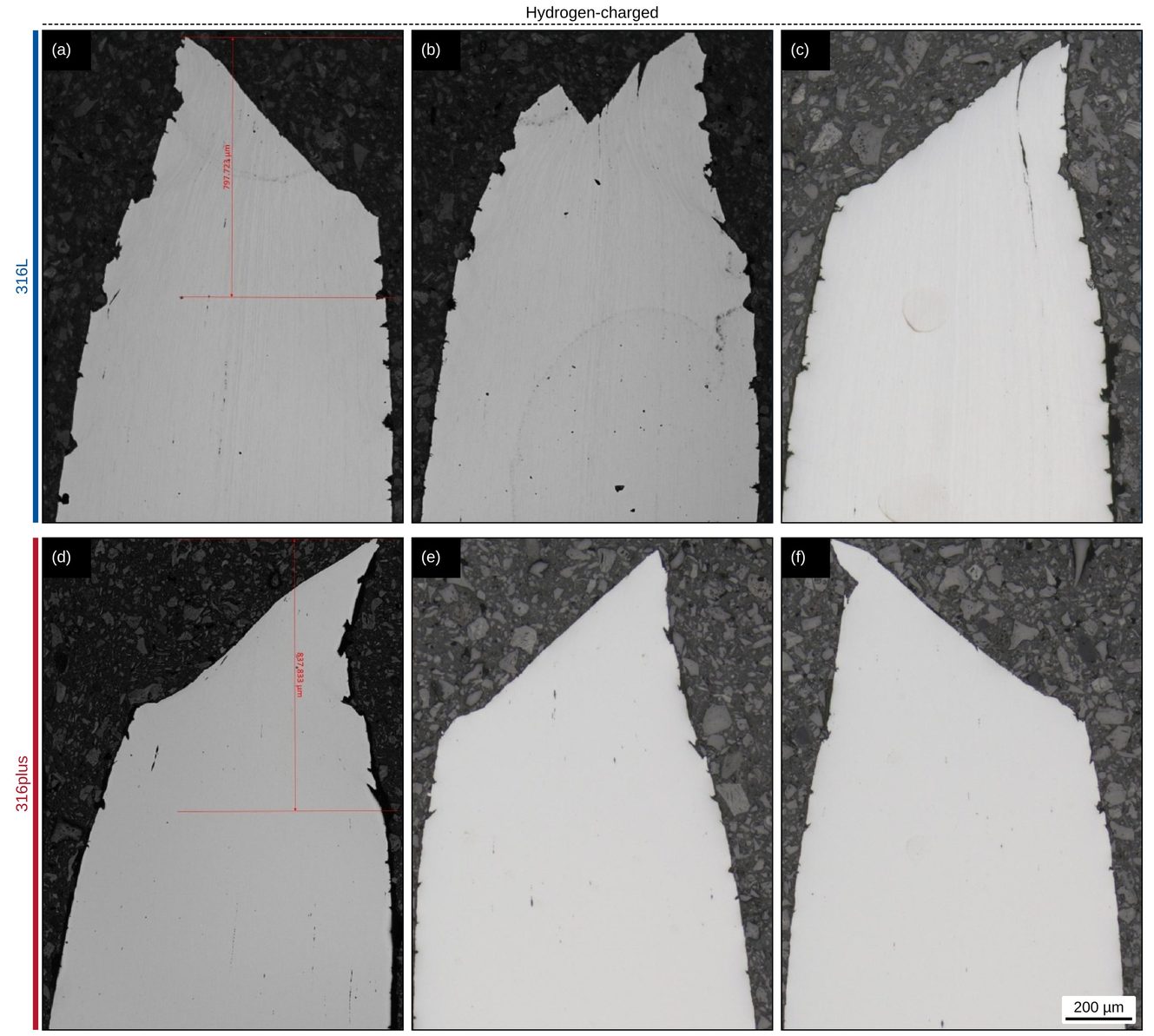}
\caption{Edge-crack distribution in three parallel samples for (a--c) hydrogen-charged 316L and (d--f) hydrogen-charged 316plus, where the analyzed region extends up to 1550~\textmu{}m from the fracture surface. All panels are at the magnification of the scale bar in (f).}
\end{figure}
\begin{figure}[H]
\centering
\includegraphics[width=15.5cm]{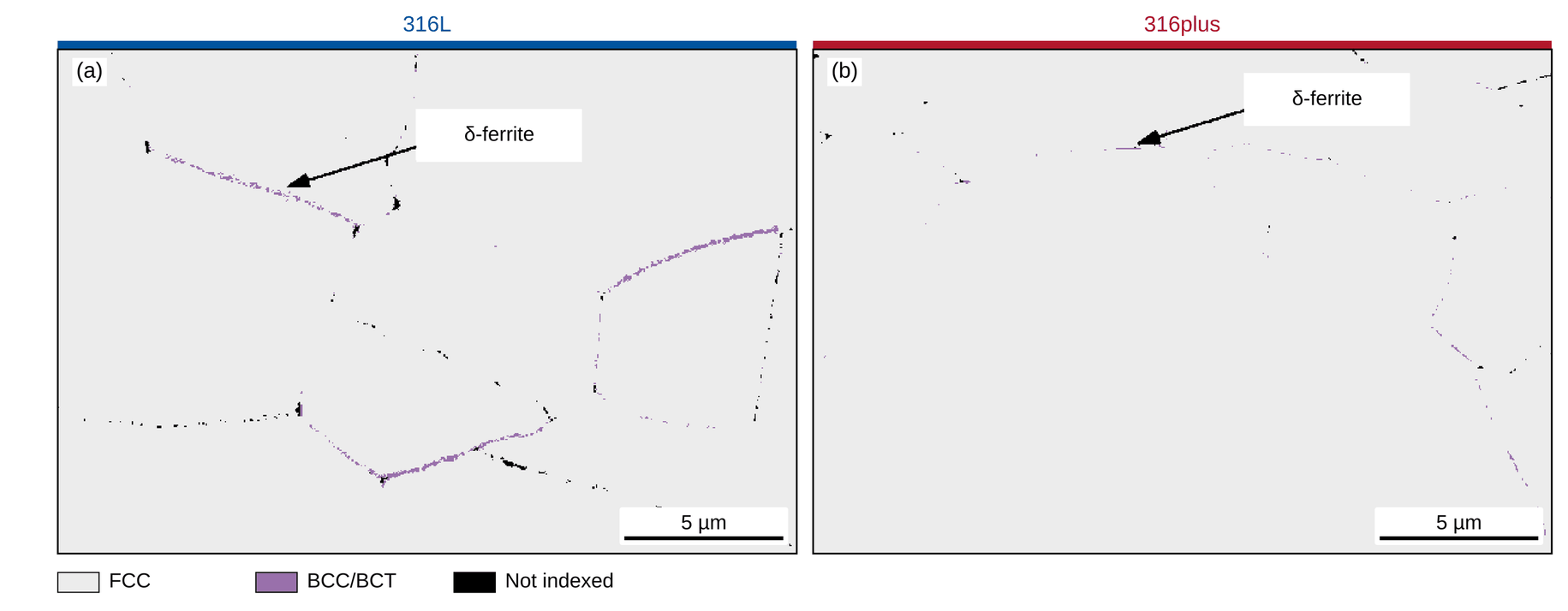}
\caption{EBSD phase maps of the undeformed sheets of (a) 316L and (b) 316plus. FCC austenite is shown in light gray, BCC/BCT in violet and non-indexed points in black, and the arrows mark \textdelta{}-ferrite.}
\end{figure}
\begin{figure}[H]
\centering
\includegraphics[width=9.0cm]{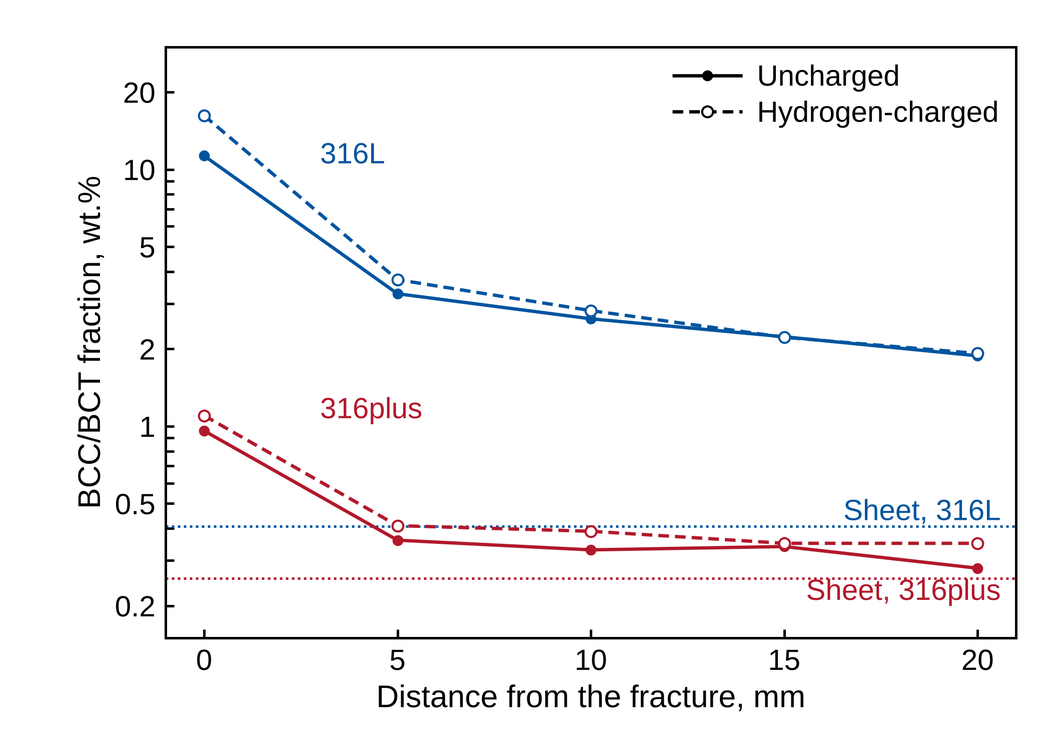}
\caption{Ferrite scope testing result, given as the BCC/BCT fraction against the distance from the fracture for uncharged (filled markers, solid lines) and hydrogen-charged (open markers, dashed lines) specimens. The dotted lines mark the undeformed sheets, 0.408~wt.\% for 316L and 0.255~wt.\% for 316plus, and the data are listed in Supplementary Table~1.}
\end{figure}

\begin{table}[H]
\caption{Test result of ferrite scope.}
\centering
\small
\begin{tabular}{l*{4}{S[table-format=2.2]}}
\toprule
 & \multicolumn{4}{c}{BCC/BCT phase fraction (wt.\%)} \\
\cmidrule(l){2-5}
Distance from the fracture (mm) & {316L} & {HC 316L} & {316plus} & {HC 316plus} \\
\midrule
0 & 11.30 & 16.20 & 0.96 & 1.10 \\
5 & 3.28 & 3.72 & 0.36 & 0.41 \\
10 & 2.62 & 2.82 & 0.33 & 0.39 \\
15 & 2.23 & 2.22 & 0.34 & 0.35 \\
20 & 1.88 & 1.92 & 0.28 & 0.35 \\
\bottomrule
\end{tabular}
\end{table}

\begin{table}[H]
\caption{Data used for comparison in Fig.~11.}
\centering
\footnotesize
\renewcommand{\arraystretch}{1.15}
\begin{tabular}{@{}>{\raggedright\arraybackslash}p{3.0cm}>{\centering\arraybackslash}p{0.9cm}>{\centering\arraybackslash}p{0.8cm}>{\raggedright\arraybackslash}p{4.9cm}>{\raggedright\arraybackslash}p{1.6cm}>{\raggedright\arraybackslash}p{1.9cm}>{\raggedright\arraybackslash}p{2.6cm}@{}}
\toprule
Fabrication method & UTS (MPa) & HEI (\%) & Charging conditions & Thickness (mm) & Strain rate & Reference \\
\midrule
\multicolumn{7}{@{}l}{316L} \\
Unclear & 678 & 13.9 & 0.5~mol/L H\textsubscript{2}SO\textsubscript{4} + 1~g/L Na\textsubscript{4}P\textsubscript{2}O\textsubscript{7}\,$\cdot$\,10H\textsubscript{2}O, charged by a current density of 20~mA/cm\textsuperscript{2} for 96~h. & 3 & 2.8~$\times$~10\textsuperscript{\textminus{}4}/s & Agyenim-Boateng et al.~[S1] \\
Hot rolling & 650 & 29.3 & 3\% NaCl + 0.3\% NH\textsubscript{4}SCN with a constant current of 50~mA, in situ charging until fracture. & 1 & 5~$\times$~10\textsuperscript{\textminus{}5}/s & Mao et al.~[S2] \\
Laser powder bed fusion & 625 & 29.9 & 1~mol/L NaCl solution containing 0.3~g/L NH\textsubscript{4}SCN for 24~h. & 0.3 & 3~$\times$~10\textsuperscript{\textminus{}4}/s & Li et al.~[S3] \\
316L laser-repaired coating & 520 & 6.0 & \multirow{5}{=}{0.5~mol/L H\textsubscript{2}SO\textsubscript{4} solution with 1~g/L thiourea, charged by a current density of 5~mA/cm\textsuperscript{2} for 10~h.} & \multirow{5}{=}{1} & \multirow{5}{=}{1~$\times$~10\textsuperscript{\textminus{}5}/s} & \multirow{5}{=}{Zhang et al.~[S4]} \\
316L laser-repaired coating/316L interface & 560 & 10.5 & & & & \\
Substrate 316L & 500 & 8.9 & & & & \\
Unclear & 657 & 3.0 & 1 N H\textsubscript{2}SO\textsubscript{4} + As\textsubscript{2}O\textsubscript{3} (0.25 g/L), charged for 24~h. & Cylinder with a diameter of 6~mm & 5.8~$\times$~10\textsuperscript{\textminus{}5}/s & Bae et al.~[S5] \\
LPBF-316L & 572 & 40.0 & 3.5\% NaCl solution without poison at a current density of 100~mA/cm\textsuperscript{2} for 4~h. & 1 & 1~$\times$~10\textsuperscript{\textminus{}5}/s & Liu et al.~[S6] \\
Hot rolling & 549 & 16.9 & 3\% NaCl aqueous solution containing 0.3\% NH\textsubscript{4}SCN with a current density of 50~A/m\textsuperscript{2} for 48~h. & 1.5 & 4.8~$\times$~10\textsuperscript{\textminus{}5}/s & Park et al.~[S7] \\
\addlinespace
\multicolumn{7}{@{}l}{304 and 304L} \\
LPBF-fabricated 304L & 659 & 8.3 & \multirow{3}{=}{0.5~mol/L H\textsubscript{2}SO\textsubscript{4} with 2~g/L thiourea, with a constant current density of 20~mA/cm\textsuperscript{2} for 1 day.} & \multirow{3}{=}{1} & \multirow{3}{=}{1~$\times$~10\textsuperscript{\textminus{}4}/s} & \multirow{3}{=}{Lee et al.~[S8]} \\
Casting fabricated 304L & 636 & 31.0 & & & & \\
Commercial 304L & 689 & 53.4 & 3 wt.\% NaCl + 0.3 wt.\% thiourea at a constant current density of 50~A/m\textsuperscript{2} for 48~h. & 0.8 & 5.21~$\times$~10\textsuperscript{\textminus{}4}/s & Kwon et al.~[S9] \\
Tungsten inert gas welding & 596 & 11.6 & 0.2~mol/L H\textsubscript{2}SO\textsubscript{4} solution with 3~g/L thiourea for 24~h at a constant current of 50~mA/cm\textsuperscript{2}. & 2 & 5.5~$\times$~10\textsuperscript{\textminus{}5}/s & Xue et al.~[S10] \\
\bottomrule
\end{tabular}
\end{table}

\subsection*{References}
{\footnotesize
\begin{enumerate}[label={[S\arabic*]}, leftmargin=2.6em, itemsep=0pt]
\item Agyenim-Boateng E, Huang S, Sheng J, Yuan G, Wang Z, Zhou J, et~al. Influence of laser peening on the hydrogen embrittlement resistance of 316L stainless steel. Surf Coat Technol. 2017;328:44--53. \url{https://doi.org/10.1016/j.surfcoat.2017.08.037}.
\item Mao LY, Luo ZA, Huang C, Zhang XM. Hydrogen embrittlement behavior in interstitial Mn--N austenitic stainless steel. Int J Hydrogen Energy. 2022;47:36716--32. \url{https://doi.org/10.1016/j.ijhydene.2022.08.211}.
\item Li S-H, Lee D-H, Zhao Y, Ramamurty U. Hydrogen-induced softening and embrittlement in 316L stainless steel fabricated using laser-powder bed fusion. Acta Mater. 2024;274:119959. \url{https://doi.org/10.1016/j.actamat.2024.119959}.
\item Zhang X, Wang Q, Xi Y, Lin Y, Dong L, Zeng H. Effect of hydrogen charging on hydrogen induced cracking behavior and mechanism of different zones at 316L SS/316L SS laser-repaired coating. Int J Hydrogen Energy. 2024;92:1030--48. \url{https://doi.org/10.1016/j.ijhydene.2024.10.294}.
\item Bae D, Lee J, Lee S, Jung K, Hwang S, Lee J. Nondestructive evaluation on hydrogen effect of 316 L stainless steel. Int J Precis Eng Man-Green Technol. 2016;3:99--103. \url{https://doi.org/10.1007/s40684-016-0013-7}.
\item Liu J, Yang H, Meng L, Liu D, Xu T, Xu D, et~al. Significance of Melt Pool Structure on the Hydrogen Embrittlement Behavior of a Selective Laser-Melted 316L Austenitic Stainless Steel. Materials. 2023;16:1741. \url{https://doi.org/10.3390/ma16041741}.
\item Park I-J, Jung J-G, Jo SY, Lee S-M, Lee Y-K. The Effect of Pre-Strain on the Resistance to Hydrogen Embrittlement in 316L Austenitic Stainless Steel. Mater Trans. 2014;55:964--70. \url{https://doi.org/10.2320/matertrans.M2014036}.
\item Lee DH, Sun B, Lee S, Ponge D, Jägle EA, Raabe D. Comparative study of hydrogen embrittlement resistance between additively and conventionally manufactured 304L austenitic stainless steels. Mater Sci Eng, A. 2021;803:140499. \url{https://doi.org/10.1016/j.msea.2020.140499}.
\item Kwon Y-J, Abdullah S, Kim S-J, Kang J-H. Enhancing hydrogen embrittlement resistance of 304L stainless steel through high-temperature solution nitriding. J Mater Res Technol. 2026;44:656--67. \url{https://doi.org/10.1016/j.jmrt.2026.07.293}.
\item Xue J, Wu H, Zhou C, Zhang Y, He M, Yan X, et~al. Effect of Heat Input on Hydrogen Embrittlement of TIG Welded 304 Austenitic Stainless Steel. Metals. 2022;12:1943. \url{https://doi.org/10.3390/met12111943}.
\end{enumerate}}

\end{document}